\documentclass[letterpaper]{article} %
\usepackage{aaai2027}  %
\usepackage[hyphens]{url}  %
\usepackage{graphicx} %
\usepackage{natbib}  %
\usepackage{caption} %
\usepackage{booktabs}

\usepackage{color}
\usepackage{epsfig}
\usepackage{graphicx}

\usepackage{booktabs}  %
\usepackage{tabularx}               %
\usepackage{ltablex}

\newcolumntype{C}{>{\centering\arraybackslash}X}
\usepackage{multirow}               %
\usepackage{diagbox}                %
\usepackage{hhline}                 %
\usepackage{color}                  %

\usepackage{booktabs}
\usepackage{extarrows}
\usepackage{makecell}
\usepackage{colortbl}
\usepackage{longtable}
\usepackage[most]{tcolorbox}
\tcbuselibrary{skins} %
\usepackage{tcolorbox}

\usepackage{amssymb}
\usepackage{amsthm}

\usepackage{adjustbox}
\usepackage{array}
\usepackage{floatflt}

\usepackage{bm}
\usepackage{nicefrac}
\usepackage{microtype}

\usepackage{changepage}
\usepackage{extramarks}
\usepackage{fancyhdr}
\usepackage{lastpage}
\usepackage{soul}
\usepackage{xspace}

\usepackage{arydshln} %

\usepackage{enumerate}
\usepackage{enumitem}  %

\usepackage{makecell}

\usepackage{pifont} %

\usepackage{algpseudocode}
\usepackage[ruled,vlined]{algorithm2e} %

\usepackage[symbol]{footmisc}

\usepackage{caption}
\usepackage{subcaption}

\usepackage{scalefnt}

\usepackage{fontawesome5}

\usepackage{siunitx}

\usepackage{listings}

\newcolumntype{L}[1]{>{\raggedright\let\newline\\\arraybackslash\hspace{0pt}}m{#1}}
\newcolumntype{R}[1]{>{\raggedleft\let\newline\\\arraybackslash\hspace{0pt}}m{#1}}

\newcommand{\sect}[1]{Section~\ref{#1}}
\newcommand{\sectapp}[1]{Appendix~\ref{#1}}

\newcommand{\eqn}[1]{Equation~\ref{#1}}

\newcommand{\tbl}[1]{Table~\ref{#1}}

\newcommand{\ignore}[1]{}

\makeatletter
\DeclareRobustCommand\onedot{\futurelet\@let@token\@onedot}
\def\@onedot{\ifx\@let@token.\else.\null\fi\xspace}

\makeatother

\definecolor{MyBlue}{rgb}{0.46, 0.50, 0.61}
\definecolor{MyDarkBlue}{rgb}{0,0.08,0.8}
\definecolor{MyDarkGreen}{RGB}{45,155,45}
\definecolor{MyDarkRed}{rgb}{0.8,0.02,0.02}
\definecolor{MyOrange}{rgb}{1.0, 0.4, 0.2}
\definecolor{MyPurple}{RGB}{111,0,255}
\definecolor{MyRed}{rgb}{0.8,0.0,0.0}
\definecolor{MyGold}{rgb}{0.75,0.6,0.12}
\definecolor{MyDarkgray}{rgb}{0.66, 0.66, 0.66}
\definecolor{MyBrown}{rgb}{0.65, 0.16, 0.16}
\definecolor{MyMutedRose}{rgb}{0.58, 0.29, 0.35}
\definecolor{JiayuanColor}{rgb}{0.60,0.43,0.48}
\definecolor{erranColor}{rgb}{24, 40, 113}

\definecolor{citecolor}{HTML}{696FAD}

\DeclareRobustCommand{\name}{\textls[-15]{GrassmannMP}\xspace}

\newif\ifpropositionfirstitem
\propositionfirstitemtrue

\definecolor{bggray}{HTML}{F5F5F5}
\definecolor{pvdblue}{HTML}{DAE8FC}
\definecolor{RoseQuartzBg}{HTML}{F7CAC9}
\definecolor{RoseQuartz}{HTML}{F5A798}
\definecolor{Serenity}{HTML}{92A8D1}
\definecolor{OrangeRed}{rgb}{1.0, 0.27, 0.0}
\definecolor{RoyalBlue}{cmyk}{1, 0.50, 0, 0}
\definecolor{Turquoise}{HTML}{0F4C81}
\definecolor{mint}{rgb}{0.24, 0.71, 0.54}
\definecolor{green}{rgb}{0.0, 0.120, 0.0}

\newdimen\abovecrulesep
\newdimen\belowcrulesep
\makeatletter
\patchcmd{\@@@cmidrule}{\aboverulesep}{\abovecrulesep}{}{}
\patchcmd{\@xcmidrule}{\belowrulesep}{\belowcrulesep}{}{}
\makeatother

\definecolor{mybluetitle}{HTML}{4B527E} %

\definecolor{mygreen}{RGB}{0,150,0}
\definecolor{boxbackground}{HTML}{F0F7FF}  %
\definecolor{boxborder}{HTML}{D0D9E5}      %
\definecolor{accentblue}{HTML}{4A86E8}     %
\definecolor{lightblue}{HTML}{EEF3FF}  %
\definecolor{bordergray}{HTML}{CCCCCC}  %
\definecolor{headerblue}{HTML}{2C5AA0}  %

\definecolor{lavenderframe}{HTML}{E6E6FA}  %
\definecolor{lighterlav}{HTML}{F5F5FF}  %
\definecolor{codegray}{rgb}{0.5,0.5,0.5}  %
\definecolor{codepurple}{HTML}{483D8B}  %
\definecolor{backcolour}{HTML}{F5F5FF}  %
\lstdefinestyle{mystyle}{
    backgroundcolor=\color{backcolour},
    commentstyle=\color{headerblue},
    keywordstyle=\color{codepurple},
    numberstyle=\tiny\color{codegray},
    stringstyle=\color{codepurple},
    basicstyle=\ttfamily\scriptsize,
    breakatwhitespace=false,
    breaklines=true,
    captionpos=b,
    keepspaces=true,
    frame=none,
    numbersep=5pt,
    showspaces=false,
    showstringspaces=false,
    showtabs=false,
    tabsize=2
}

\definecolor{jsonkey}{RGB}{44, 130, 201}     %
\definecolor{jsonstring}{RGB}{255, 140, 0}   %
\definecolor{jsonnumber}{RGB}{34, 139, 34}   %

\lstdefinelanguage{json}{
    basicstyle=\ttfamily\small,
    numbers=left,
    numberstyle=\tiny\color{gray},
    stepnumber=1,
    numbersep=5pt,
    showstringspaces=false,
    breaklines=true,
    frame=none,
    backgroundcolor=\color{gray!5},
    literate=
     *{:}{{{\color{jsonkey}:}}}{1}
      {,}{{{\color{jsonkey},}}}{1}
      {"}{{{\color{jsonstring}"}}}{1}
      {[}{{{\color{jsonkey}[}}}{1}
      {]}{{{\color{jsonkey}]}}}{1}
      {0}{{{\color{jsonnumber}0}}}{1}
      {1}{{{\color{jsonnumber}1}}}{1}
      {2}{{{\color{jsonnumber}2}}}{1}
      {3}{{{\color{jsonnumber}3}}}{1}
      {4}{{{\color{jsonnumber}4}}}{1}
      {5}{{{\color{jsonnumber}5}}}{1}
      {6}{{{\color{jsonnumber}6}}}{1}
      {7}{{{\color{jsonnumber}7}}}{1}
      {8}{{{\color{jsonnumber}8}}}{1}
      {9}{{{\color{jsonnumber}9}}}{1}
}

\newtcblisting{jsonbox}{
  listing engine=listings,
  colback=gray!3!white,
  colframe=gray!75!black,
  boxrule=0.4mm,
  arc=2mm,
  outer arc=2mm,
  breakable,
  enhanced,
  listing only,
  listing options={language=json}
}

\newtcolorbox{promptbox}[2][]{ %
    enhanced,
    breakable,
    boxsep=5pt,
    left=9pt,
    right=7pt,
    top=5pt,
    bottom=5pt,
    colback=boxbackground,
    colframe=boxborder,
    boxrule=0.5pt,
    arc=4pt,
    frame hidden, %
    borderline west={3pt}{0pt}{accentblue},
    shadow={0.5pt}{0.5pt}{1.5pt}{black!10},
    fontupper=\normalsize,
    title=#2, %
    colbacktitle=accentblue, %
    coltitle=white,         %
    fonttitle={\fontsize{9}{11}\selectfont\bfseries}, %
    attach boxed title to top left={yshift=-2.5mm, xshift=3.2mm},
    boxed title style={
        enhanced,
        left=3pt,
        right=3pt,
        top=1pt,    %
        bottom=1pt, %
        boxsep=2pt,
        arc=3pt,
        boxrule=0pt,
        colback=accentblue,
    },
    #1 %
}

\newtcolorbox{notitlepromptbox}[1][]{
    enhanced,
    breakable,
    boxsep=5pt,          %
    left=9pt,            %
    right=7pt,           %
    top=5pt,             %
    bottom=5pt,          %
    colback=boxbackground,
    colframe=boxborder,
    boxrule=0.5pt,
    arc=4pt,             %
    frame hidden,
    borderline west={3pt}{0pt}{accentblue},  %
    shadow={0.5pt}{0.5pt}{1.5pt}{black!10},  %
    notitle,
    fontupper=\normalsize,    %
    #1
}

\newtcolorbox{onebox}[2][]{
    enhanced, 
    center title,
    left*=0pt, right*=0pt,
    boxsep=2pt, left=5pt, right=5pt,
    skin first=enhanced,
    skin middle=enhanced,
    skin last=enhanced,
    colframe = mybluetitle!90,
  colback  = mybluetitle!10,
    fonttitle=\bfseries\rmfamily\fontfamily{phv}\selectfont,
    title={\footnotesize\strut{#2}  \refstepcounter{subsubsection} \addcontentsline{toc}{subsubsection}{\string\numberline{\thesubsubsection}#2}
    },
    #1
    }

\colorlet{osfirst}{teal!50}
\colorlet{ossecond}{teal!30}
\colorlet{osthird}{teal!10}
\colorlet{lavenderfirst}{violet!50}
\colorlet{lavendersecond}{violet!30}
\colorlet{lavenderthird}{violet!10}

\theoremstyle{plain}
\newtheorem{theorem}{Theorem}
\newtheorem{lemma}{Lemma}
\newtheorem{proposition}{Proposition}

\theoremstyle{definition}
\newtheorem{definition}{Definition}
\newtheorem{assumption}{Assumption}

\theoremstyle{remark}

\usepackage{graphicx}
\usepackage{xspace}
\usepackage{adjustbox}
\usepackage{array}
\usepackage{enumitem}
\usepackage{multirow}
\usepackage{longtable}
\usepackage{tabularx}
\usepackage{xltabular}
\usepackage{threeparttable}
\usepackage{siunitx}

\usepackage{amsmath}
\usepackage{amssymb}
\usepackage{amsfonts}
\usepackage{mathtools}
\usepackage{bm}
\usepackage{dsfont}

\usepackage{subcaption}
\usepackage{tikz}
\usepackage{pgfplots}
\pgfplotsset{compat=1.16}
\usepackage{listings}

\usepackage{cleveref}

\usepackage[most]{tcolorbox}
\usepackage{lipsum}

\usepackage[toc,page,header]{appendix}

\usepackage{pifont}
\usepackage{tcolorbox}
\usepackage{listings} %
\usepackage{caption}
\usepackage{lipsum} %
\usepackage{fontawesome5}
\usepackage{microtype}

\definecolor{tableblue}{RGB}{201,226,239}

\makeatletter
\def\@BTrule[#1]{%
  \ifx\longtable\undefined
    \let\@BTswitch\@BTnormal
  \else\ifx\hline\LT@hline
    \nobreak
    \let\@BTswitch\@BLTrule
  \else
     \let\@BTswitch\@BTnormal
  \fi\fi
  \global\@thisrulewidth=#1\relax
  \ifnum\@thisruleclass=\tw@\vskip\@aboverulesep\else
  \ifnum\@lastruleclass=\z@\vskip\@aboverulesep\else
  \ifnum\@lastruleclass=\@ne\vskip\doublerulesep\fi\fi\fi
  \@BTswitch}
\makeatother

 {\begin{list}{}%
         {\setlength{\leftmargin}{#1}}%
         \item[]%
 }
 {\end{list}}

\definecolor{bestBase}{HTML}{D44478}
\definecolor{secondBase}{HTML}{FFAA33}
\definecolor{thirdBase}{HTML}{FFDD33}

\colorlet{bestLight}{bestBase!20!white}
\colorlet{secondLight}{secondBase!20!white}
\colorlet{thirdLight}{thirdBase!20!white}

\title{\name: Grassmann Manifold Learning for Multi-follower \\ Stackelberg Games}
\author{
    Qixiu Li\textsuperscript{\rm 1},
    Xiaoyong Li\textsuperscript{\rm 1,}\thanks{Corresponding authors.},
    Xiang Zhu\textsuperscript{\rm 1,}\footnotemark[1],
    Zhongzhi He\textsuperscript{\rm 2}, 
    Yuehua Zhang\textsuperscript{\rm 3}
}

 \affiliations{
    \textsuperscript{\rm 1}National University of Defense Technology \\
    \textsuperscript{\rm 2}Changchun University of Science and Technology \\
    \textsuperscript{\rm 3}University of Glasgow \;\;

    \{lqx, sayingxmu, zhuxiang\}@nudt.edu.cn
}

\newenvironment{acks}{\section*{Acknowledgments}}{}

\begin{document}

\maketitle

\providecommand{\paperCodeAvailability}{Code is provided in the supplementary materials.}
\begin{abstract}
Online learning in Stackelberg games admits near-optimal regret bounds when a single leader interacts with one follower per round. In the multi-player setting, where a leader simultaneously commits against $K$ heterogeneous followers in every round, existing methods typically treat each response in isolation rather than exploiting coalition structure shared across responses. We propose GrassmannMP, which projects the stacked follower-response matrix onto a rank-$k$ subspace via per-action singular value decomposition and runs a linear optimistic learner on the resulting Grassmann projector. Let $d_\psi$ be the dimension of the linear span of the projector features, bounded above by $d_\psi\le n(n+1)/2$ due to their symmetry. Under an exact off-policy response oracle, exact projector-feature realizability, a uniform spectral gap, sub-Gaussian noise, and controlled action-optimization error, we prove a high-probability OFUL guarantee expressed in $d_\psi$, with worst-case dependence $\widetilde O(d_\psi\sqrt{T})$ for fixed problem scales. The Grassmannian intrinsic dimension $k(n-k)$ describes local geometry but does not by itself bound the lifted linear-design rank. Empirically, we evaluate GrassmannMP on the multi-player Newsvendor Pricing Game (NPG) and a one-dimensional Stackelberg game. On the multi-player NPG, GrassmannMP reduces cumulative-regret AUC by $38.05\%$ relative to the baselines, while its per-follower reward variance indicates stable performance across heterogeneous followers. 
\end{abstract}

\begin{links}
	\link{Code}{https://github.com/TechCloud-x/GrassmannMP}
\end{links}

\section{Introduction}\label{sec:intro}
Stackelberg games \cite{guo2026pricing,alvarez2025neural,frankel2025finite,conitzer2006computing} formalize hierarchical strategic interaction in which a leader commits first and a follower best-responds. This asymmetry underlies much of modern algorithmic economics, spanning Bayesian persuasion \cite{bacchiocchi2024online,yang2024computational}, principal-agent design \cite{feng2026contextual}, security games \cite{hammar2025adaptive,liu2025datasentinel,tambe2011security}, algorithmic pricing \cite{cesabianchi2024newsvendor,GISA}, and strategic classification \cite{tan2025strategy,hardt2016strategic}; when follower utilities are unknown a priori, online formulations let the leader learn from repeated play \cite{Balcan-ICLR2026,Harris-NeurIPS2024}.

\begin{figure}[t]
    \centering
    \includegraphics[width=\linewidth]{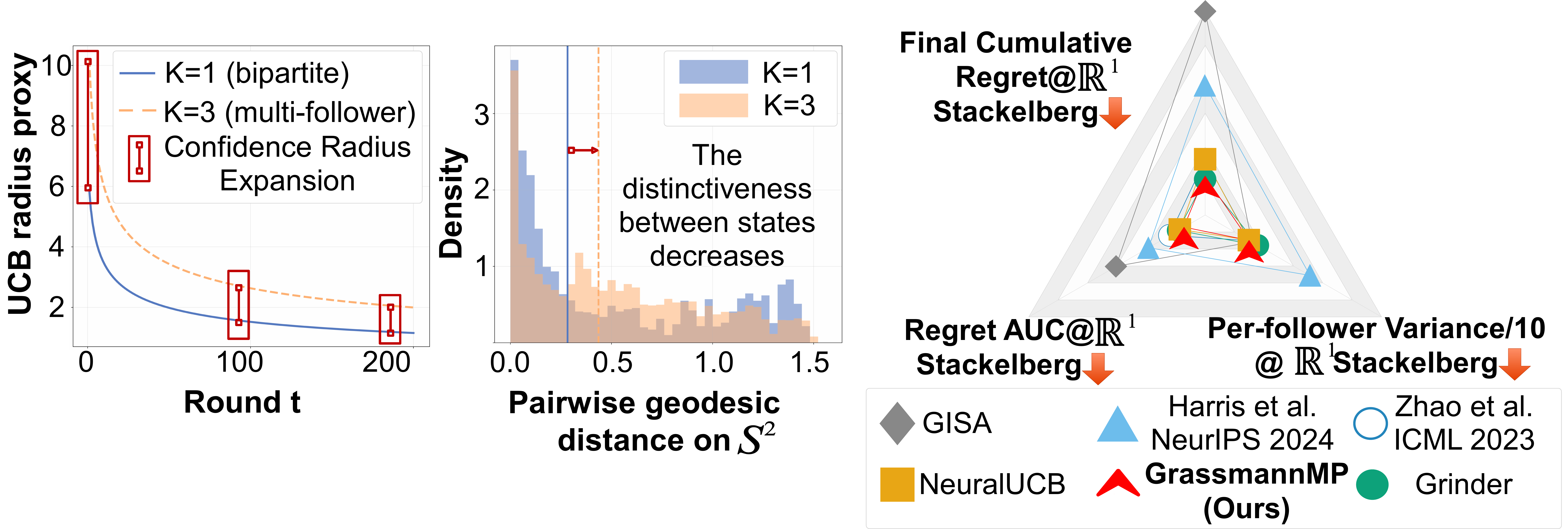}
    \caption{\textit{\textbf{Left.}} Schematic comparison of separate and shared multi-follower representations, which red boxes mark the radius blow-up. \textit{\textbf{Middle.}} Grassmann projection of the stacked response matrix, reducing distinctiveness. \textit{\textbf{Right.}} Comparison on three $\mathbb{R}^1$-Stackelberg metrics~\cite{GISA,Luo-Bayati-ICLR2025}, which \name gets the best results.
    } 
    \label{fig: teaser}
\end{figure}

Yet real-world hierarchical interactions almost invariably couple a leader to $K$ heterogeneous followers committing simultaneously. The multi-retailer Newsvendor Pricing Game (NPG) \cite{cui2026shortagesim,cesabianchi2024newsvendor} and principal-multi-agent contracting \cite{das2026optimally,guruganesh2024contracting} both tie a single leader to a population of strategic followers with idiosyncratic costs, demand sensitivities, or incentives that one committed action must accommodate jointly. Recent contextual Stackelberg formulations \cite{Harris-NeurIPS2024,Balcan-ICLR2026} model heterogeneity by sampling one of $K$ types per round; our leader instead confronts all $K$ followers simultaneously in each round, so an action induces $K$ coupled best-responses whose high-dimensional geometry motivates the analysis.

The dominant online Stackelberg templates---UCB-style optimism \cite{rusmevichientong2010linearly,auer2002using,lai1985asymptotically}, posterior sampling, and contextual-bandit reductions, which do not directly specify how to represent simultaneous responses. Running $K$ separate estimators would require follower-level reward contributions absent from our scalar-feedback protocol, while concatenation produces a feature family whose span can be as large as $Kn$. Since standard OFUL bounds depend linearly (up to logarithms) on the relevant feature-span dimension, these observations motivate a shared representation but do not by themselves imply that a manifold representation improves regret.

Yet no online Stackelberg learner explicitly represents simultaneous follower responses through an action-dependent coalition subspace. Low-rank structure is useful in stochastic contextual matrix bandits \cite{jun2019bilinear,lu2021low,jang2023online}, motivating us to test an analogous representation for Stackelberg response matrices. Grassmann-manifold tools have a long offline history \cite{bendokat2024grassmann} but remain nascent in sequential decision making. The intrinsic dimension $k(n-k)$ describes the local geometry of rank-$k$ projectors \cite{pimentel2015subspace}; for a linear optimistic learner on vectorized projectors, however, the relevant statistical quantity is the dimension $d_\psi$ of their global linear span, which can exceed the manifold dimension because of curvature.

We propose \name, a Grassmann-manifold learner for the single-leader, $K$-heterogeneous-follower Stackelberg bandit. At each candidate leader action, \name forms the stacked matrix of follower responses produced by an offline-trained normalizing flow inherited from \cite{GISA} and extracts its top-$k$ right singular subspace via per-action singular value decomposition. The resulting orthogonal projector lies on $\mathrm{Gr}(k,n)$, and \name runs a self-normalized linear bandit on its vectorization. We prove a high-probability regret bound in terms of $d_\psi:=\dim\operatorname{span}\{\psi(a):a\in\mathcal A\}$, with $d_\psi\le n(n+1)/2$ because all projector features are symmetric. This is a global linear-design quantity rather than the local intrinsic dimension $k(n-k)$. On the multi-player NPG, \name reduces normalized cumulative-regret AUC by $38.05\%$ relative to the strongest adapted reference method; on the multi-player $\mathbb R^1$ Stackelberg game it attains the lowest AUC with second-best final cumulative regret and reward among applicable methods.

In summary, our main contributions are summarized as:
\begin{itemize}
\item We introduce \name, an online Stackelberg learner that represents cross-follower coalition geometry through Grassmann-manifold projection. 

\item We prove a high-probability OFUL bound governed by projector-feature linear-span dimension $d_\psi$, while distinguishing it from the local manifold dimension $k(n-k)$.

\item We show that $d_\psi\le n(n+1)/2$ and explain why no general $k(n-k)$ determinant bound follows from manifold dimension alone.

\item We evaluate \name on multi-player NPG and $\mathbb{R}^1$ Stackelberg game settings. Our method obtains consistent Regret AUC gain and stable per-follower behavior across heterogeneous followers.
\end{itemize}
\section{Setup \& Preliminaries}\label{sec:preliminary}

\textbf{Notations.} We adopt standard linear-algebra notation ($\|\cdot\|$ Euclidean 2-norm \cite{feng2023activity}, $\|\cdot\|_A$ the weighted $A$-norm, $\langle\cdot,\cdot\rangle$ Euclidean inner product, $I_d$ identity, $[N]:=\{1,\ldots,N\}$, and $\tilde{\mathcal O}(\cdot)$ suppressing polylogarithmic factors). A complete symbol table is collected in \sectapp{app-sec:notation}; manifold-specific notation is introduced in \sect{sec:method}.

\noindent\textbf{Problem formulation and online protocol.} 
We consider a single-leader, $K$-heterogeneous-follower repeated Stackelberg game with horizon $T\in\mathbb{N}$. The leader has a compact action set $\mathcal{A}\subset\mathbb{R}^{d_a}$, and each follower $j\in[K]$ shares a common compact action set $\mathcal{B}\subset\mathbb{R}^{d_b}$. Follower $j$ holds a private utility parameter $\theta_j\in\Theta$ (unknown to the leader) and a strictly concave per-round utility $u_j(\cdot,\cdot\,;\theta_j):\mathcal{A}\times\mathcal{B}\to\mathbb{R}$. At each round $t\in[T]$, the protocol unfolds in three steps: \emph{(i)} the leader commits to an action $a_t\in\mathcal{A}$, observable to all followers; \emph{(ii)} each follower $j\in[K]$ best-responds via the (single-valued) map $b_j(a_t):=\arg\max_{b\in\mathcal{B}}u_j(a_t,b\,;\theta_j)$, producing the joint response $\mathbf{b}(a_t)=(b_1(a_t),\ldots,b_K(a_t))\in\mathcal{B}^{K}$; \emph{(iii)} the leader receives a noisy scalar reward:
\begin{equation}\label{eq:reward}
r_t \;=\; \sum_{j=1}^{K} f\bigl(a_t,b_j(a_t)\bigr) \;+\; \xi_t,
\end{equation}
where $f:\mathcal{A}\times\mathcal{B}\to\mathbb{R}$ is the leader's per-follower stage payoff (with $|f|\leq R_{\max}<\infty$) and $\xi_t$ is mean-zero noise (Assumption~\ref{assump:noise}). The leader observes only the scalar $r_t$; the joint response $\mathbf{b}(a_t)$ is latent. We write $\bar r(a):=\mathbb{E}[r_t\mid a_t=a]=\sum_{j=1}^{K} f(a,b_j(a))$ for the conditional-expected reward, $a^\star:=\arg\max_{a\in\mathcal{A}}\bar r(a)$ for a per-round optimal leader action, and $r^\star:=\bar r(a^\star)$. Let $\mathcal{F}_t:=\sigma(a_1,r_1,\ldots,a_t,r_t)$ be the $\sigma$-algebra generated by the history through round $t$, with $\mathcal{F}_0$ encoding the prior knowledge; the sequence $\{\mathcal{F}_t\}_{t\geq 0}$ forms a filtration. We measure the performance of any leader policy through the cumulative expected regret, benchmarked against the per-round optimal action $a^\star$ available in hindsight:
\begin{equation}\label{eq:regret}
R(T) \;:=\; \sum_{t=1}^{T}\bigl(r^\star-\bar r(a_t)\bigr).
\end{equation}

\noindent\textbf{Simulator-assisted response query oracle.} Forming the coalition projector of \sect{sec:method} requires evaluating the joint best response $\mathbf{b}(a)=(b_1(a),\ldots,b_K(a))$ at candidate actions $a\in\mathcal{A}$ not necessarily committed in past rounds. We formalize this stronger-than-bandit information model through an oracle $\mathsf{O}_{\mathrm{br}}(a,j)=b_j(a)$. If the candidate set has size $m$, \name makes $mK$ off-policy response queries per reward-observation round; the regret horizon $T$ counts reward observations and does not charge oracle calls. Admissible instantiations include analytic evaluation under fully specified follower utilities, a follower-side simulator, or an offline response model. The theorem below assumes exact oracle output; approximation error is outside its scope and is discussed in \sectapp{app-sec:oracle-details}. Reward observation and oracle access remain distinct: the leader observes only the noisy scalar $r_t$ after committing to $a_t$.

\noindent\textbf{Comparison to contextual Stackelberg.} The oracle $\mathsf{O}_{\mathrm{br}}$ is strictly stronger than the bandit-feedback model of \citet{Harris-NeurIPS2024} and \citet{Balcan-ICLR2026}. Our results therefore concern simulator-assisted Stackelberg learning rather than ordinary bandit-feedback learning. In the empirical comparison (\sect{sec:experiments}), every adapted reference method receives the same oracle; a bandit-feedback-only variant is left for future work. We make the following assumptions.

\begin{assumption}[\textbf{Bounded leader parameter}]\label{assump:bounded-parameter}
The unknown leader parameter $\theta^\star$ is bounded as $\|\theta^\star\|\leq S$, where $S>0$.
\end{assumption}

\begin{assumption}[\textbf{Bounded action sets}]\label{assump:bounded-action-sets}
The leader's action set $\mathcal{A}\subset\mathbb{R}^{d_a}$, follower action set $\mathcal{B}\subset\mathbb{R}^{d_b}$ are compact, with finite diameters $D_\mathcal{A}:=\sup_{a,a'\in\mathcal{A}}\|a-a'\|<\infty$, $D_\mathcal{B}:=\sup_{b,b'\in\mathcal{B}}\|b-b'\|<\infty$.
\end{assumption}

\begin{assumption}[\textbf{Sub-Gaussian reward noise}]\label{assump:noise}
The noise sequence $\{\xi_t\}_{t\geq 1}$ is conditionally mean-zero and $\sigma$-sub-Gaussian, with $\sigma>0$ known. Formally, for all $\eta\in\mathbb{R}$ and all $t\geq 1$,
$
\mathbb{E}\!\left[e^{\eta\,\xi_t}\,\bigm|\,\mathcal{F}_{t-1}\right] \;\leq\; \exp\!\left(\frac{\eta^{2}\sigma^{2}}{2}\right).
$
This implies $\mathbb{E}[\xi_t\mid\mathcal{F}_{t-1}]=0$ for all $t\geq 1$.
\end{assumption}

\begin{assumption}[\textbf{Follower best-response regularity}]\label{assump:br-regularity}
For every follower $j\in[K]$, the utility $u_j(a,\cdot\,;\theta_j)$ is strictly concave on $\mathcal{B}$ for every fixed $a\in\mathcal{A}$, so that the best-response $b_j(a)$ is single-valued. In addition, there exists a finite constant $L_b>0$, common to all $j\in[K]$, such that $b_j(\cdot)$ is Lipschitz on $\mathcal{A}$. The mathematical formal expression is given as:
\begin{equation}
\|b_j(a)-b_j(a')\| \;\leq\; L_b\,\|a-a'\|, \ \forall\,a,a'\in\mathcal{A},\;j\in[K].
\end{equation}
\end{assumption}

\subsection{Regularized Least Squares \& Confidence Sets}\label{sec:rls}

We record the standard frequentist tools developed by \cite{abbasi2011improved} for estimating an unknown parameter from linear observations.

Consider an arbitrary predictable sequence of feature vectors $(x_1,\ldots,x_t)\subset\mathbb{R}^{d}$ and corresponding scalar observations $(r_1,\ldots,r_t)$ obeying the linear regression model,
$
r_s \;=\; \langle x_s,\theta^\star\rangle \;+\; \xi_s, \ s\in[t],
$
where $\theta^\star\in\mathbb{R}^{d}$ is the unknown parameter from Assumption~\ref{assump:bounded-parameter} and $\xi_s$ satisfies Assumption~\ref{assump:noise}. Let $\lambda>0$ be a fixed regularization parameter. The pre-round regularized sample covariance $V_t$ and the regularized least-squares (RLS) estimator $\hat\theta_t$ are expressed as:
\begin{equation}\label{eq:ridge}
 V_t \;:=\; \lambda I_{d} \;+\; \sum_{s=1}^{t-1} x_s x_s^{\top}, \qquad \hat\theta_t \;:=\; V_t^{-1}\sum_{s=1}^{t-1} x_s\,r_s.
\end{equation}

\begin{proposition}[Theorem 2 of \cite{abbasi2011improved}]\label{prop:rls-concentration}
Fix any $\delta\in(0,1)$. Under Assumption~\ref{assump:bounded-parameter} and Assumption~\ref{assump:noise}, with probability at least $1-\delta$, simultaneously for all $t\geq 1$ and all $x\in\mathbb{R}^{d}$,
$
\|\hat\theta_t-\theta^\star\|_{V_t} \;\leq\; \beta_{t,\delta,\lambda}^{\mathrm{RLS}}, \  \bigl|\langle x,\hat\theta_t-\theta^\star\rangle\bigr| \;\leq\; \|x\|_{V_t^{-1}}\,\beta_{t,\delta,\lambda}^{\mathrm{RLS}},
$
where the confidence bound an be expressed as:
\begin{equation}\label{eq:beta_rls}
 \beta_{t,\delta,\lambda}^{\mathrm{RLS}} \;:=\; \sigma\sqrt{\log\det(V_t/\lambda I_d)+2\log(1/\delta)} \;+\; \sqrt{\lambda}\,S.
\end{equation}
\end{proposition}

Proposition~\ref{prop:rls-concentration} produces the following sequence of confidence ellipsoids enclosing the true parameter.

\begin{definition}\label{def:rls-ellipsoid}
For $\delta\in(0,1)$ and $\lambda>0$, the RLS confidence ellipsoid at round $t$ is mathematically formulated as:
\begin{equation}
\mathcal{E}_{t,\delta,\lambda}^{\mathrm{RLS}} \;:=\; \bigl\{\theta\in\mathbb{R}^{d}:\|\theta-\hat\theta_t\|_{V_t}\leq \beta_{t,\delta,\lambda}^{\mathrm{RLS}}\bigr\}.
\end{equation}
\end{definition}

The \emph{elliptical potential lemma} below controls the cumulative growth of $\|x_s\|_{V_s^{-1}}$ and converts the per-round radius into a horizon-level regret bound.

\begin{proposition}[Elliptical potential; Lemma 11 of \cite{abbasi2011improved}]\label{prop:elliptical-potential}
For any $\lambda>0$ and sequence $(x_1,\ldots,x_t)\subset\mathbb{R}^{d}$, we have formulated:
\begin{equation}
\sum_{s=1}^{t}\min\!\left\{1,\|x_s\|_{V_s^{-1}}^{2}\right\}
\leq 2\log\!\frac{\det(V_{t+1})}{\det(\lambda I_d)}.
\end{equation}
If $\|x_s\|\leq L_x$ for all $s$, then the formal  process is as follow:
\begin{equation}
\begin{aligned}
\sum_{s=1}^{t}\|x_s\|_{V_s^{-1}}^{2}
&\leq 2c_{\lambda,L_x}\log\!\frac{\det(V_{t+1})}{\det(\lambda I_d)},\\
c_{\lambda,L_x}&:=\max\{1,L_x^2/\lambda\}.
\end{aligned}
\end{equation}
\end{proposition}

\section{Methodology}\label{sec:method}

\subsection{Multi-Follower Challenge \& Hypothesis}\label{subsec:multifollower-challenge}

We instantiate the bipartite manifold embedding inherited from \cite{GISA} as a fixed normalizing flow $M_\phi:\mathcal{A}\times\mathcal{B}\to\mathbb{S}^{n-1}$. 
For every follower $j\in[K]$ we set $m_j(a):=M_\phi(a,b_j(a))\in\mathbb{S}^{n-1}\subset\mathbb{R}^{n}$, the embedded best-response of follower $j$ to the leader's action $a$.

\noindent\textbf{Two ambient-feature references.} We contrast \name with a per-follower representation using $K$ separate $n$-dimensional features and a concatenated representation in $\mathbb{R}^{Kn}$. Standard OFUL bounds scale, up to logarithms and problem-scale constants, as the relevant \emph{linear-span dimension} times $\sqrt T$; they do not scale as the square root of that dimension. Because separate estimators also require follower-level reward feedback absent from our scalar-feedback protocol, we use these constructions only for representation-level comparison; precise feedback and scale qualifications are given in \sectapp{app-sec:strawman-derivation}.

\noindent\textbf{Coalition-geometry hypothesis.} We treat the coalition rank $k\leq\min(K,n)$ as a modeling choice: the rows of $M_K(a)\in\mathbb{R}^{K\times n}$ are assumed to be well summarized by its top-$k$ right-singular subspace. The projector deliberately discards singular values, row ordering, and follower identity. Consequently, its exact reward realizability below is a strong sufficiency assumption, not a consequence of low numerical rank. The present experimental artifacts do not contain singular-value spectra, so our experiments do not independently verify this hypothesis; $k$ is selected as a hyperparameter.

\subsection{Manifold \& Parametrization}\label{subsec:grassmann-stiefel}

\textbf{Grassmann manifold.} The manifold $\mathrm{Gr}(k,n)$ collects all $k$-dimensional linear subspaces of $\mathbb{R}^{n}$, equivalently the rank-$k$ orthogonal projectors $\{P\in\mathbb{R}^{n\times n}:P^{\top}=P,\,P^{2}=P,\,\mathrm{rank}(P)=k\}$. We endow it with the canonical $\mathrm{O}(n)$-invariant Riemannian structure under which $\mathrm{Gr}(k,n)\cong\mathrm{O}(n)/(\mathrm{O}(k)\times\mathrm{O}(n-k))$ \cite{edelman1998geometry}.

\noindent\textbf{Stiefel parametrization.} The compact Stiefel manifold $\mathcal{V}_k(\mathbb{R}^{n}):=\{V\in\mathbb{R}^{n\times k}:V^{\top}V=I_k\}$ collects orthonormal $k$-frames in $\mathbb{R}^{n}$. The map $\Phi:\mathcal{V}_k(\mathbb{R}^{n})\to\mathbb{R}^{n^{2}}$, $\Phi(V):=\mathrm{vec}(VV^{\top})$, surjects onto the projection-feature image $\mathcal{M}:=\{\mathrm{vec}(P):P\in\mathrm{Gr}(k,n)\}\subset\mathbb{R}^{n^{2}}$ with fibre $\mathrm{O}(k)$, realizing $\mathrm{Gr}(k,n)$ as an embedded submanifold of $\mathbb{R}^{n^{2}}$ that is amenable to linear-bandit techniques.

\begin{lemma}[Intrinsic dimension via Stiefel chart]\label{lem:stiefel-chart}
For every $P_0=V_0V_0^{\top}\in\mathcal{M}$, the tangent space $T_{P_0}\mathcal{M}\subset\mathbb{R}^{n^{2}}$ has dimension exactly $k(n-k)$. Consequently $\mathcal{M}$ is a smooth embedded submanifold of $\mathbb{R}^{n^{2}}$ with $\dim\mathcal{M}=k(n-k)$, and admits a chart locally bi-Lipschitz to $\mathbb{R}^{k(n-k)}$.
\end{lemma}

The proof, given in \sectapp{app-sec:proof-stiefel}, decomposes the Stiefel tangent space $T_{V_0}\mathcal{V}_k$ into vertical and horizontal components and identifies the latter, of dimension $k(n-k)$, with the image of $d\Phi_{V_0}$. An orbit-dimension count agrees: rank-$k$ symmetric idempotents form a single $\mathrm{O}(n)$-orbit under conjugation with stabilizer $\mathrm{O}(k)\times\mathrm{O}(n-k)$, hence $\dim\mathrm{Gr}(k,n)=\dim\mathrm{O}(n)-\dim\mathrm{O}(k)-\dim\mathrm{O}(n-k)=k(n-k)$.

\begin{lemma}[Principal-angle metric]\label{lem:principal-angle}
For $P,Q\in\mathrm{Gr}(k,n)$ with orthonormal bases $V_P,V_Q\in\mathcal{V}_k(\mathbb{R}^{n})$, let $\theta_1,\ldots,\theta_k\in[0,\pi/2]$ denote the principal angles defined by $\cos\theta_i:=\sigma_i(V_P^{\top}V_Q)$, $i\in[k]$. Then
$
d_{\mathrm{Gr}}(P,Q):=\Bigl(\textstyle\sum_{i=1}^{k}\theta_i^{2}\Bigr)^{1/2}
$
is a metric on $\mathrm{Gr}(k,n)$ and equals the geodesic distance under the canonical $\mathrm{O}(n)$-invariant Riemannian structure.
\end{lemma}

Lemma~\ref{lem:principal-angle} is proved in \sectapp{app-sec:proof-angle}. These lemmas identify the local geometric dimension $k(n-k)$ and a natural smoothness metric. Importantly, local manifold dimension does not by itself bound the rank of a global linear design matrix; the regret analysis below therefore uses the linear-span dimension $d_\psi$.

\subsection{Coalition Subspace via Stacked-Response SVD}\label{subsec:coalition-svd}

Fix a candidate leader action $a\in\mathcal{A}$. We stack the embedded follower responses into the matrix $M_K(a)\in\mathbb{R}^{K\times n}$ with rows $m_j(a)^{\top}$ and let $M_K(a)=U(a)\,\Sigma(a)\,V(a)^{\top}$ denote any thin SVD, with $V(a)\in\mathbb{R}^{n\times k}$ collecting the top-$k$ right singular vectors ordered by decreasing singular value. The coalition projector and its Euclidean lift are defined as:
\begin{equation}\label{eq:projector-feature}
\begin{aligned}
P(a) &:= V(a)V(a)^{\top} \in \mathrm{Gr}(k,n), \\
\psi(a) &:= \mathrm{vec}(P(a)) \in \mathcal{M} \subset \mathbb{R}^{n^{2}}.
\end{aligned}
\end{equation}
\begin{assumption}[\textbf{Uniform spectral separation}]\label{assump:spectral-gap}
For the chosen $k$, there is $\gamma>0$ such that
$\sigma_k(M_K(a))-\sigma_{k+1}(M_K(a))\geq\gamma$ for every $a\in\mathcal A$, with $\sigma_{k+1}=0$ when the condition is met $k=\min(K,n)$.
\end{assumption}
This assumption makes $P(a)$ unique and stable despite the basis ambiguity of $V(a)$. Moreover, $\|\psi(a)\|^2=\|P(a)\|_F^2=k$. This definition is mathematically formulated as:
\begin{equation}
\begin{aligned}
\mathcal L_\psi&:=\operatorname{span}\{\psi(a):a\in\mathcal A\},\\
d_\psi&:=\dim(\mathcal L_\psi)\leq n(n+1)/2,
\end{aligned}
\end{equation}
where the inequality follows because every $P(a)$ is symmetric.

\noindent\textbf{Geometric versus linear dimension.} The projector image has intrinsic dimension $k(n-k)$, whereas OFUL depends on $d_\psi$, the dimension of its global linear span. In general $d_\psi$ need not be bounded by $k(n-k)$; geometry can reduce the bound only when the action-induced projector family has a correspondingly small span.

\subsection{The \name Algorithm}\label{subsec:algorithm}

\name maintains a single regularized least-squares estimator on the projector features $\{\psi(a_s)\}_{s<t}$ and selects each round's action by the standard linear-UCB rule. Concretely, at round $t\in[T]$:
\begin{enumerate}[leftmargin=1.4em,topsep=2pt,itemsep=2pt]
\item \textbf{Feature construction.} For every candidate action $a\in\mathcal{A}$, query the frozen flow $M_\phi$ at $\{(a,b_j(a))\}_{j\in[K]}$, form $M_K(a)$, extract $V(a)$ via thin SVD, and assemble $\psi(a)=\mathrm{vec}(V(a)V(a)^{\top})$.
\item \textbf{Estimator update.} Update the regularized covariance $V_t$ and the RLS estimator $\hat\theta_t$ using \eqn{eq:ridge}, instantiated with feature $x_s=\psi(a_s)$ and dimension $d=n^{2}$.
\item \textbf{Optimistic action selection.} With $U_t(a):=\langle\hat\theta_t,\psi(a)\rangle+\beta_t\|\psi(a)\|_{V_t^{-1}}$, choose an $\eta_t$-approximate maximizer satisfying
$
U_t(a_t)\geq\sup_{a\in\mathcal A}U_t(a)-\eta_t,
$
with $\beta_t$ specified by Lemma~\ref{lem:effective-dim}; observe the noisy reward $r_t$ via Eq.~\ref{eq:reward}, and append $(a_t,r_t)$ to the history.
\end{enumerate}
The full pseudocode and per-round computational analysis are deferred to \sectapp{app-sec:algorithm-pseudocode}.

\noindent\textbf{Computational note.} For a finite candidate set of size $m$, each reward round uses $mK$ response-oracle queries and $m$ thin SVDs, plus ambient covariance updates and Mahalanobis evaluations. Exact enumeration gives $\eta_t=0$ relative to that candidate set. A continuous-action implementation is covered by Theorem~\ref{thm:main-regret} only when its optimization errors satisfy a stated bound on $\sum_t\eta_t$.

\begin{table*}[t]
    \Huge
    \centering
    \resizebox{\textwidth}{!}{%
    \begin{tabular}{l|cccccc}
    \toprule
     & Balcan et al.~\cite{Balcan-ICLR2026} & GISA~\cite{GISA} & Luo \& Bayati~\cite{Luo-Bayati-ICLR2025} & Harris et al.~\cite{Harris-NeurIPS2024} & Zhao et al.~\cite{Zhao-ICML2023} & \textbf{\name~(Ours)} \\
    \midrule
    Feature & $\mathbf{u}(\mathbf{z},\mathbf{x})\!\in\!\mathbb{R}^{K}$ & $\phi(a,b)\!\in\!\mathbb{S}^{D-1}$ & $x_s\!\in\!\mathbb{R}^{d}$ & $\mathbf{1}_{\sigma^{(\mathbf{x})}}\!\in\!\{0,1\}^{K}$ & $\phi(a,b)\!\in\!\mathbb{R}^{d}$ & $\psi(a){=}\mathrm{vec}(P(a))\!\in\!\mathbb{R}^{n^{2}}$ \\
    Geometry & $\Delta^{K}$ & $\mathbb{S}^{D-1}$ & $\mathbb{R}^{d}$ & $\mathcal{E}_{\mathbf{z}}\!\subset\!\Delta^{K}$ & $\mathcal{H}\!\subset\!C(\mathcal{A}{\times}\mathcal{B})$ & $\mathrm{Gr}(k,n)$ \\
    Complexity quantity & $K$ & $D$ & $d$ & $K$ & $N(\epsilon,\mathcal{H})$ & $d_\psi\le n(n+1)/2$ \\
    Reported/derived $R(T)$ & $\tilde{O}(K\sqrt{T})$ &  no closed-form report & $\tilde{O}(d\sqrt{T})$ & $\tilde{O}(T^{2/3})$ & $O\!\left(T^{\frac{d+1}{d+2}}\right)$ & $\tilde{O}(d_\psi\sqrt T)$ \\
    \bottomrule
    \end{tabular}%
    }
    \caption{
    Fundamental differences in core learning principles across online Stackelberg learners.
    }\label{tab:grassmann-differences}
\end{table*}

\subsection{Regret Guarantee}\label{subsec:regret}

The regret analysis hinges on two structural assumptions linking the latent reward to the projector feature.

\begin{assumption}[\textbf{Realizability on the projector feature}]\label{assump:realizability}
The leader parameter $\theta^\star\in\mathbb{R}^{n^{2}}$ of Ass.~\ref{assump:bounded-parameter}, with $\|\theta^\star\|\leq S$, satisfies the linear representation $\bar r(a)=\langle\theta^\star,\psi(a)\rangle$ for $a\in\mathcal{A}$.
\end{assumption}

Assumption~\ref{assump:realizability} instantiates the regression model of \sect{sec:rls} with $x_s=\psi(a_s)$ and $d=n^{2}$. Because $\psi$ omits singular values and follower labels, it requires $\bar r(a)=\bar r(a')$ whenever $P(a)=P(a')$; it is therefore conditional and may fail even when $M_K(a)$ is low rank.

\begin{assumption}[\textbf{Lipschitz reward on the Grassmannian}]\label{assump:lipschitz-grassmann}
There exists a finite constant $L>0$ such that $|\bar r(a)-\bar r(a')|\leq L\,d_{\mathrm{Gr}}(P(a),P(a'))$ for every $a,a'\in\mathcal{A}$.
\end{assumption}

Under Assumption~\ref{assump:realizability}, this condition holds with
$L=\sqrt{2}S$ because
$\|P-P'\|_F\leq\sqrt{2}\,d_{\mathrm{Gr}}(P,P')$. We retain it for geometric
interpretation; it is not used to replace $d_\psi$ by intrinsic dimension.

\begin{lemma}[Linear-span determinant and confidence radius]\label{lem:effective-dim}
Suppose Assumptions~\ref{assump:bounded-parameter}, \ref{assump:noise}, and \ref{assump:realizability} hold. Fix $\delta\in(0,1)$ and $\lambda>0$, and set
\begin{equation}
D_t:=d_\psi\log\!\left(1+\frac{(t-1)k}{\lambda d_\psi}\right).
\end{equation}
For any data $(a_1,\ldots,a_{t-1})\subset\mathcal{A}$,
\begin{equation}\label{eq:effective-dim}
\log\det(V_t/\lambda I_{n^{2}})\leq D_t.
\end{equation}
Consequently, with probability at least $1-\delta$ simultaneously for all $t\geq 1$, it has:
\begin{equation}
\|\hat\theta_t-\theta^\star\|_{V_t}\leq\beta_t:=\sigma\sqrt{D_t+2\log(1/\delta)}+\sqrt{\lambda}\,S.
\end{equation}
\end{lemma}

The proof in \sectapp{app-sec:proof-effective-dim} uses rank at most $d_\psi$, trace $(t-1)k$, and AM--GM. No step identifies $d_\psi$ with the intrinsic dimension $k(n-k)$.

\begin{theorem}[Regret of \name]\label{thm:main-regret}
Suppose Assumptions~\ref{assump:bounded-parameter}, \ref{assump:noise}, \ref{assump:spectral-gap}, and \ref{assump:realizability} hold. Run \name with $\lambda>0$, $\beta_t$ from Lemma~\ref{lem:effective-dim}, and optimization errors $\eta_t\geq0$. For every $\delta\in(0,1)$, with probability at least $1-\delta$,
\begin{equation}\label{eq:main-regret}
\begin{aligned}
R(T)&\leq2\beta_T\sqrt{2c_{\lambda,k}T D_{T+1}}
+\sum_{t=1}^T\eta_t,\\
c_{\lambda,k}&:=\max\{1,k/\lambda\}.
\end{aligned}
\end{equation}
For fixed problem scales and summable optimization error, this is mathematically formulated as
$\widetilde{\mathcal O}(d_\psi\sqrt T)$.
\end{theorem}

\noindent\textbf{Proof sketch.} Confidence and approximate optimism give
$\bar r(a^\star)-\bar r(a_t)\leq2\beta_t\|\psi(a_t)\|_{V_t^{-1}}+\eta_t$.
Cauchy--Schwarz, Proposition~\ref{prop:elliptical-potential}, and
\eqn{eq:effective-dim} yield \eqn{eq:main-regret}. More detail can be found in 
\sectapp{app-sec:proof-main-regret}.

\subsection{Comparison \& Discussion}\label{subsec:comparison}

\textbf{What geometry does and does not imply.} The Grassmann construction supplies an invariant coalition representation and may reduce $d_\psi$ for a restricted action-induced projector family. However, $k(n-k)$ is only its local intrinsic dimension: even rank-one projectors can span the entire $n(n+1)/2$-dimensional symmetric-matrix space. We therefore make neither a generic $k(n-k)$-based improvement over ambient baselines nor a matching minimax lower-bound claim.

\noindent\textbf{Scope of the guarantee.} Theorem~\ref{thm:main-regret} is conditional on the stronger off-policy response oracle, a uniform SVD gap, and exact linear realizability after discarding singular values and follower labels. Finite-set enumeration is covered with $\eta_t=0$ relative to that set; continuous or one-step gradient search requires explicit control of $\sum_t\eta_t$. Approximate oracle output and model misspecification are not included in the theorem.

\begin{table*}[!t]
    \huge
    \centering
    \resizebox{\textwidth}{!}{
    \begin{tabular}{l|ccccc}
\toprule
\multicolumn{6}{c}{\textbf{Multi-player NPG}}\\
\midrule
Method & Final cumulative regret $R(T)$ $\downarrow$ & Final average regret $R(T)/T$ $\downarrow$ & Regret AUC $\downarrow$ & Final cumulative reward $\uparrow$ & Avg Ranking \\
\midrule
NeuralUCB~\cite{NeuralUCB} \textcolor{gray}{\Large{[ICML'2020]}}          & \underline{7.88}  & \underline{0.0394} & \underline{5.2253}  & \underline{108.689}  & 2    \\
Grinder~\cite{Grinder} \textcolor{gray}{\Large{[NeurIPS'2020]}}         & 9.13   & 0.0456 & 5.9724   & 107.435  & 3    \\
Zhao et al.~\cite{Zhao-ICML2023} \textcolor{gray}{\Large{[ICML'2023]}}       & 16.64  & 0.0832 & 8.5252  & 99.9331  & 4    \\
Harris et al.~\cite{Harris-NeurIPS2024} \textcolor{gray}{\Large{[NeurIPS'2024]}}  & 18.95  & 0.0947 & 9.4372  & 97.6180   & 5    \\
Luo \& Bayati.~\cite{Luo-Bayati-ICLR2025} \textcolor{gray}{\Large{[ICLR'2025]}}    & 23.39  & 0.1169 & 14.6991  & 93.1781  & 6    \\
GISA~\cite{GISA} \textcolor{gray}{\Large{[AAAI'2026]}}               & 95.69  & 0.4784 & 48.5952  & 20.8749  & 8    \\
Balcan et al.~\cite{Balcan-ICLR2026} \textcolor{gray}{\Large{[ICLR'2026]}}     & 40.14  & 0.2007 & 20.3406  & 76.4238  & 7    \\
\textbf{GrassmannMP (Ours)}   & \textbf{5.68}   & \textbf{0.0284} & \textbf{3.2368}   & \textbf{110.887}  & 1    \\
\bottomrule
\toprule
\multicolumn{6}{c}{\textbf{Multi-player $\mathbb{R}^1$ Stackelberg}}\\
\midrule
Method & Final cumulative regret $R(T)$ $\downarrow$ & Final average regret $R(T)/T$ $\downarrow$ & Regret AUC $\downarrow$ & Final cumulative reward $\uparrow$ & Avg Ranking \\
\midrule
NeuralUCB~\cite{NeuralUCB} \textcolor{gray}{\Large{[ICML'2020]}}          & 472.82  & 2.3641  & \underline{246.715}  & 1781.31  & 3.5    \\
Grinder~\cite{Grinder} \textcolor{gray}{\Large{[NeurIPS'2020]}}         & \textbf{302.02}  & \textbf{1.5101}  & 264.325  & \textbf{1951.83}  & 1.25 \\
Zhao et al.~\cite{Zhao-ICML2023} \textcolor{gray}{\Large{[ICML'2023]}}       & 470.53  & 2.3526  & 348.940   & 1783.60   & 3.25    \\
Harris et al.~\cite{Harris-NeurIPS2024} \textcolor{gray}{\Large{[NeurIPS'2024]}}  & 1098.28  & 5.4913  & 554.642  & 1181.77  & 5    \\
Luo \& Bayati.~\cite{Luo-Bayati-ICLR2025} \textcolor{gray}{\Large{[ICLR'2025]}}    & -        & -        & -        & -        & -    \\
GISA~\cite{GISA} \textcolor{gray}{\Large{[AAAI'2026]}}               & 1728.11  & 8.6405  & 872.965  & 544.371  & 6    \\
Balcan et al.~\cite{Balcan-ICLR2026} \textcolor{gray}{\Large{[ICLR'2026]}}     & -        & -        & -        & -        & -    \\
\textbf{GrassmannMP (Ours)}   & \underline{331.49}  & \underline{1.6574}  & \textbf{206.834}  & \underline{1922.64}  & 1.75 \\
\bottomrule
    \end{tabular}
}
    \caption{Model comparison across Multi-player NPG and $\mathbb{R}^1$ Stackelberg settings with heterogeneous follower=3. 
    The best results are highlighted in bold, while second-best results are indicated with underlines.
    }\label{tab:model_comparison}
\end{table*}

\section{Experiments}\label{sec:experiments}
In this section, we delve into our experimental methodology aimed at evaluating the performance and validating the efficacy of \name. 
Specifically, our experiments are designed to explore the following \textit{Research Questions} (RQ), elucidating key aspects of our approach:

\noindent \textbf{RQ1}: 
Does Grassmann projection alter the feature representation and its global linear span relative to other methods?

\noindent \textbf{RQ2}: Does \name attain SOTA performance across multi-player NPG and $\mathbb{R}^1$ Stackelberg benchmarks?

\noindent \textbf{RQ3}: Does \name's subspace design yield equitable per-follower reward distribution in multi-player settings?

\noindent \textbf{RQ4}: Does the number of heterogeneous followers in different scenarios affect the performance of the algorithm?

\begin{figure*}[!t]  %
  \centering
  \begin{subfigure}[b]{0.45\textwidth} %
    \centering
    \includegraphics[width=\textwidth, keepaspectratio]{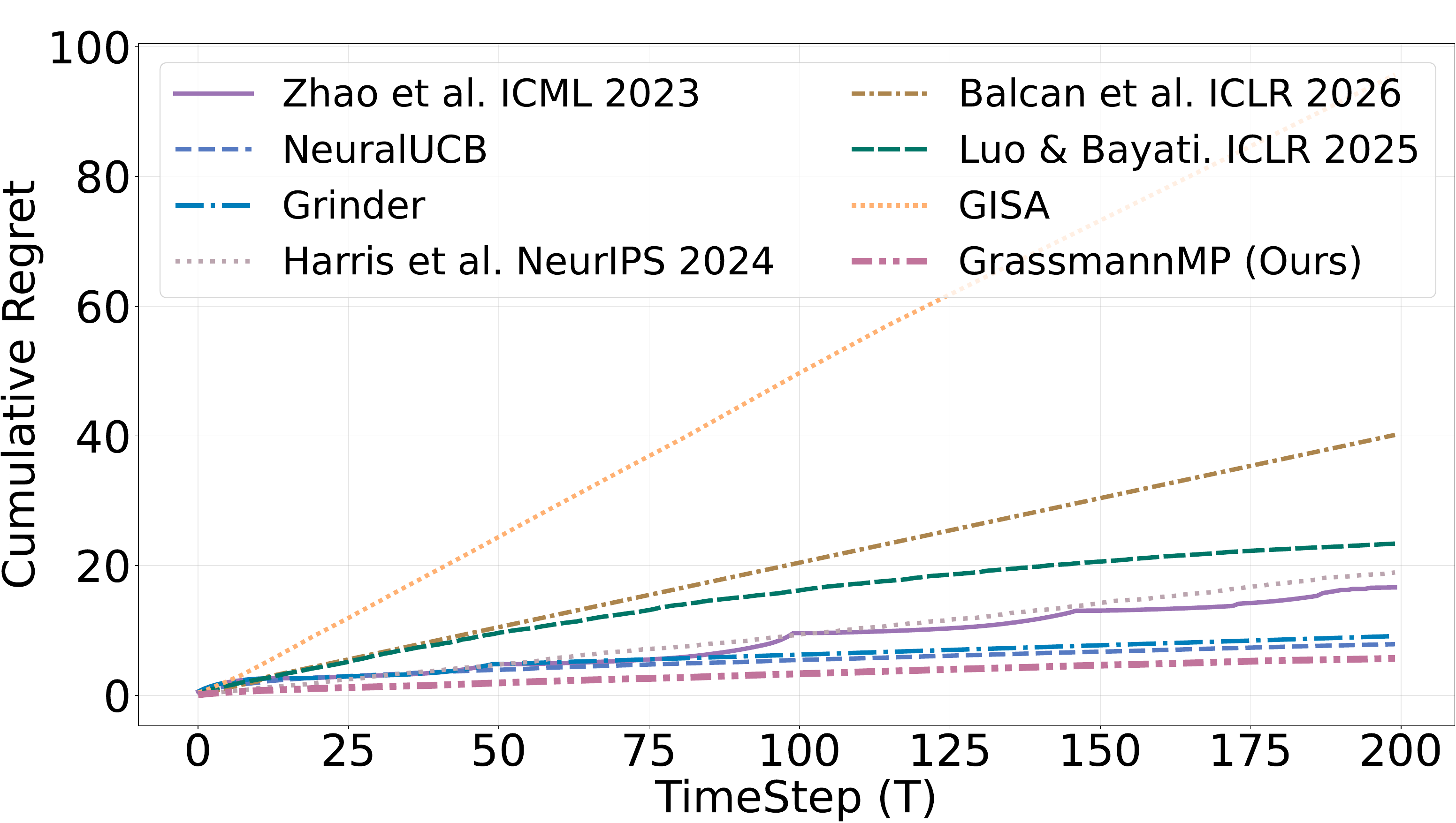} %
    \caption{Multi-player NPG Average Cumulative Regret.} %
    \label{fig:npg-regert} %
  \end{subfigure}
  \begin{subfigure}[b]{0.45\textwidth}
    \centering
    \includegraphics[width=\textwidth, keepaspectratio]{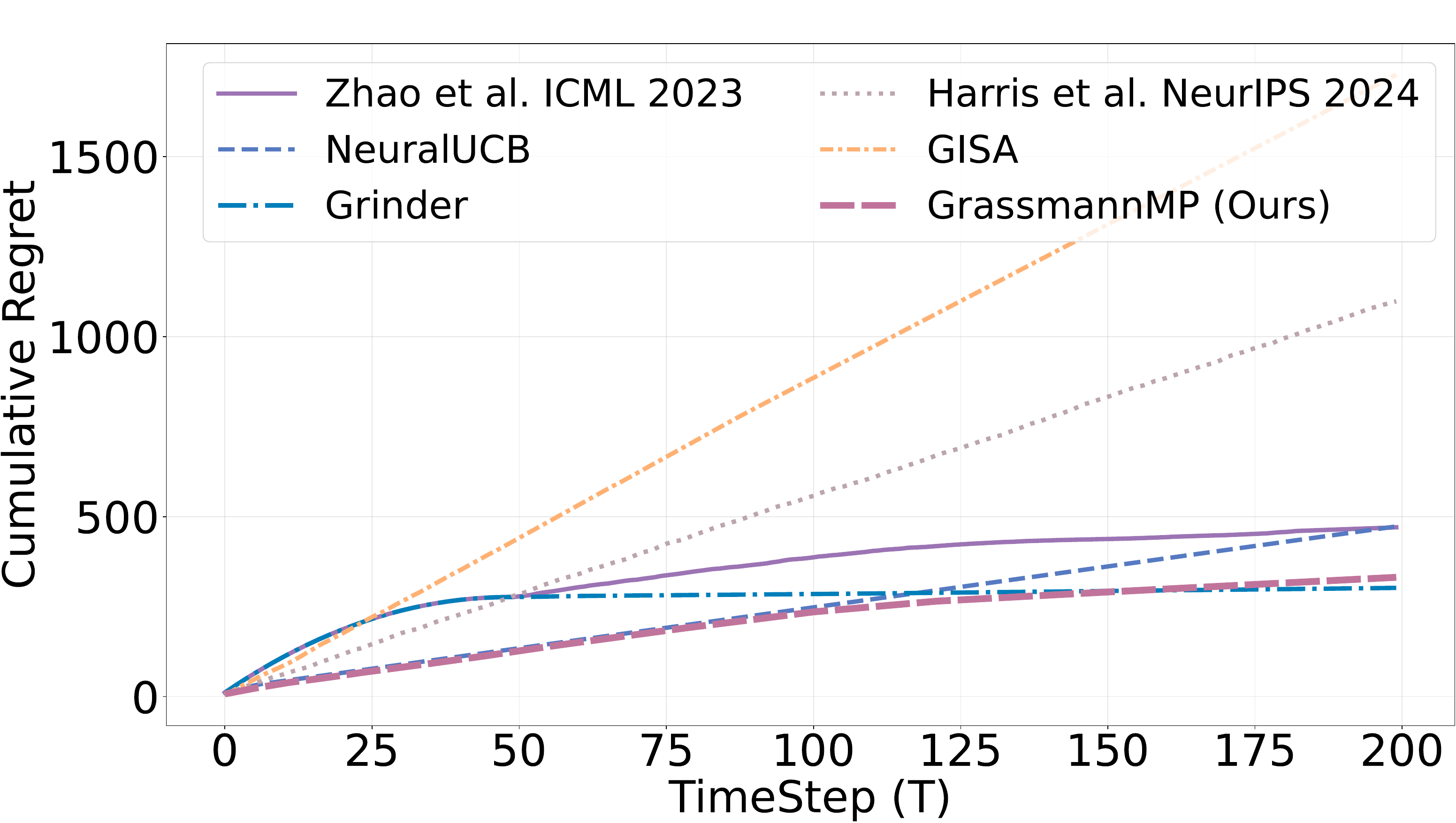}
    \caption{Multi-player $\mathbb{R}^1$ Average Cumulative Regret.}
    \label{fig:r1-regert}
  \end{subfigure}
  \caption{Simulation results on Multi-player NPG and Multi-player $\mathbb{R}^1$ Stackelberg.} %
  \label{fig:regert-npg&stack1} %
\end{figure*}

\subsection{Experimental Settings}\label{sec:experiments-set}

\noindent\textbf{Evaluation Metrics.} Following \cite{GISA,Balcan-ICLR2026,Luo-Bayati-ICLR2025}, we use five complementary metrics: final cumulative regret $R(T)$, final average regret $R(T)/T$, Regret AUC $\mathrm{AUC}_R:=T^{-1}\sum_{t=1}^T R(t)$, final cumulative reward, and cross-follower reward variance. The last quantity measures dispersion. More detailed in App.~\ref{app-sec:evaluaion-metric}.

\noindent\textbf{Compared Methods.} We benchmark \name against seven representative baselines spanning four design philosophies. Neural confidence-bound bandits are represented by NeuralUCB~\cite{NeuralUCB}. Strategic-classification learners are represented by Grinder~\cite{Grinder}. Online Stackelberg learners cover four regimes, Zhao et al.~\cite{Zhao-ICML2023}, Luo and Bayati~\cite{Luo-Bayati-ICLR2025}, Harris et al.~\cite{Harris-NeurIPS2024}, and Balcan et al.~\cite{Balcan-ICLR2026}.Manifold learning is represented by GISA~\cite{GISA}. All baselines are receives the same response oracle $\mathsf O_{\rm br}$. More details are in Appendix.~\ref{app-sec:backbone-and-baseline}.

\noindent\textbf{Implementation Details.} All experiments run on Intel(R) Xeon(R) Platinum 8462Y+ CPU and NVIDIA A800 GPU with 80~GB memory. The coalition rank $k$, ridge regularizer $\lambda$, and confidence multiplier are tuned on a held-out validation seed and frozen across five evaluation seeds. Following~\cite{GISA}, each run 1000 simulations. More in App. \ref{app-sec:implementation details}.

\subsection{Logical Analysis (RQ1)}\label{sec:logic-analysis}

\tbl{tab:grassmann-differences} contrasts the native feature spaces and guarantees. \name maps each stacked response matrix to a rank-$k$ projector, whose local manifold dimension is $k(n-k)$ but whose OFUL complexity is governed by $d_\psi\leq n(n+1)/2$. 
Specifically, concerning geometric representation, our framework models multi-follower interactions via a Grassmann manifold, which characterizes $k$-dimensional subspaces of $\mathbb{R}^n$. Intuitively, this approach compresses the complex multi-follower state space into a low-dimensional latent subspace. Compared to \cite{GISA}, which relies on normalizing flows to capture state evolution, \name exhibits significantly lower representational overhead. Furthermore, unlike \cite{Harris-NeurIPS2024}'s approach utilizing side information, our manifold transformation explicitly disentangles the underlying data geometry \cite{ahn2022riemannian}, this intrinsic structuring automatically filters out redundant transformations, yielding a more parsimonious and efficient state representation.
See Appendix~\ref{app-sec:rank-diagnostic} for more detail.

\subsection{Simulation Analysis (RQ2)}\label{sec:overall-perform}
With $K{=}3$ heterogeneous followers, we evaluate \name on Multi-player NPG and Multi-player $\mathbb{R}^1$ Stackelberg. On Multi-player NPG, \name reduces the final cumulative regret $R(T)$ by $94\%$ relative to the flow-based GISA~\cite{GISA} and outperforms all baselines (\tbl{tab:model_comparison}). On Multi-player $\mathbb{R}^1$ Stackelberg, \name achieves an average metric ranking of $1.75$ across all measures. 
Notably, \name attains the top performance under the Regret AUC metric and ranks second across all remaining benchmarks. This indicates that our method yields the slowest growth in cumulative regret relative to the baselines throughout the simulation rollouts. We attribute this robustness to our proposed manifold mapping, which effectively decomposes and projects high-dimensional states in complex multi-follower environments, thereby mitigating representational complexity.
Figure \ref{fig:regert-npg&stack1} further demonstrates that \name exhibits the lowest Regret AUC, indicating that it possesses excellent coordination in balancing rewards and regret. More detail can be found in Appendix \ref{app-sec:exp-vary-number-follower}.

\begin{table}[t]
    \huge
    \centering
    \resizebox{.475\textwidth}{!}{
    \begin{tabular}{l|c}
\toprule
Method & \makecell{Cross-follower reward variance \\ (dispersion) $\downarrow$} \\
\midrule
NeuralUCB~\cite{NeuralUCB} \textcolor{gray}{\Large{[ICML'2020]}}          & \underline{4318.49}  \\
Grinder~\cite{Grinder} \textcolor{gray}{\Large{[NeurIPS'2020]}}         & 5208.1   \\
Zhao et al.~\cite{Zhao-ICML2023} \textcolor{gray}{\Large{[ICML'2023]}}       & 4357     \\
Harris et al.~\cite{Harris-NeurIPS2024} \textcolor{gray}{\Large{[NeurIPS'2024]}}  & 10307.1  \\
Luo \& Bayati.~\cite{Luo-Bayati-ICLR2025} \textcolor{gray}{\Large{[ICLR'2025]}}    & -        \\
GISA~\cite{GISA} \textcolor{gray}{\Large{[AAAI'2026]}}               & 4579.44  \\
Balcan et al.~\cite{Balcan-ICLR2026} \textcolor{gray}{\Large{[ICLR'2026]}}     & -        \\
\textbf{GrassmannMP (Ours)}   & \textbf{4308.53}  \\
\bottomrule
    \end{tabular}
}
    \caption{Per-follower reward variance \cite{wu2025adaptive,zhu2026design} in the multi-player $\mathbb{R}^1$ Stackelberg game (follower=3). The best results are highlighted in bold, while the second-best results are indicated with underlines.
    }\label{tab:multiplayer_fairness}
\end{table}

\subsection{Follower Coordination Analysis (RQ3)}\label{sec:multi-player-fairness}
\tbl{tab:multiplayer_fairness} presents per-follower reward variance for the Multi-player $\mathbb{R}^1$ Stackelberg game. Thanks to the coalition subspace design $P(a){=}V(a)V(a)^\top$ from Equation \eqref{eq:projector-feature}, which compresses the $K$ heterogeneous follower responses onto a shared rank-$k$ projector, \name achieves the best per-follower reward variance performance across all applicable methods.
First, these findings demonstrate that our model successfully performs multi-follower reward allocation without reliance on dispersion regularization. Second, they reveal that our algorithm yields stable reward distributions across varying follower populations. Notably, compared to the manifold-mapping baseline \cite{GISA}, \name reduces cross-follower reward variance by 5.9\%. This empirical gain confirms that our approach adaptively preserves equitable reward allocation amid the followers' evolving state dynamics throughout the simulation.
Notably, \cite{Harris-NeurIPS2024} proposes a regret minimization approach leveraging side information for Stackelberg game settings. In contrast, our model encodes multi-follower information via Grassmann manifold projection, outperforming this baseline by 58.19\% in terms of Regret AUC. We hypothesize this substantial gain stems from the inherent complexity of multi-follower state information: our manifold-based encoding scheme amplifies the representation of task-relevant features, ultimately yielding enhanced cross-follower coordination.

\subsection{Heterogeneous Multi-player Analysis (RQ4)}\label{sec:multi-player-ana}
\begin{figure}[t]
    \centering
    \includegraphics[width=\linewidth]{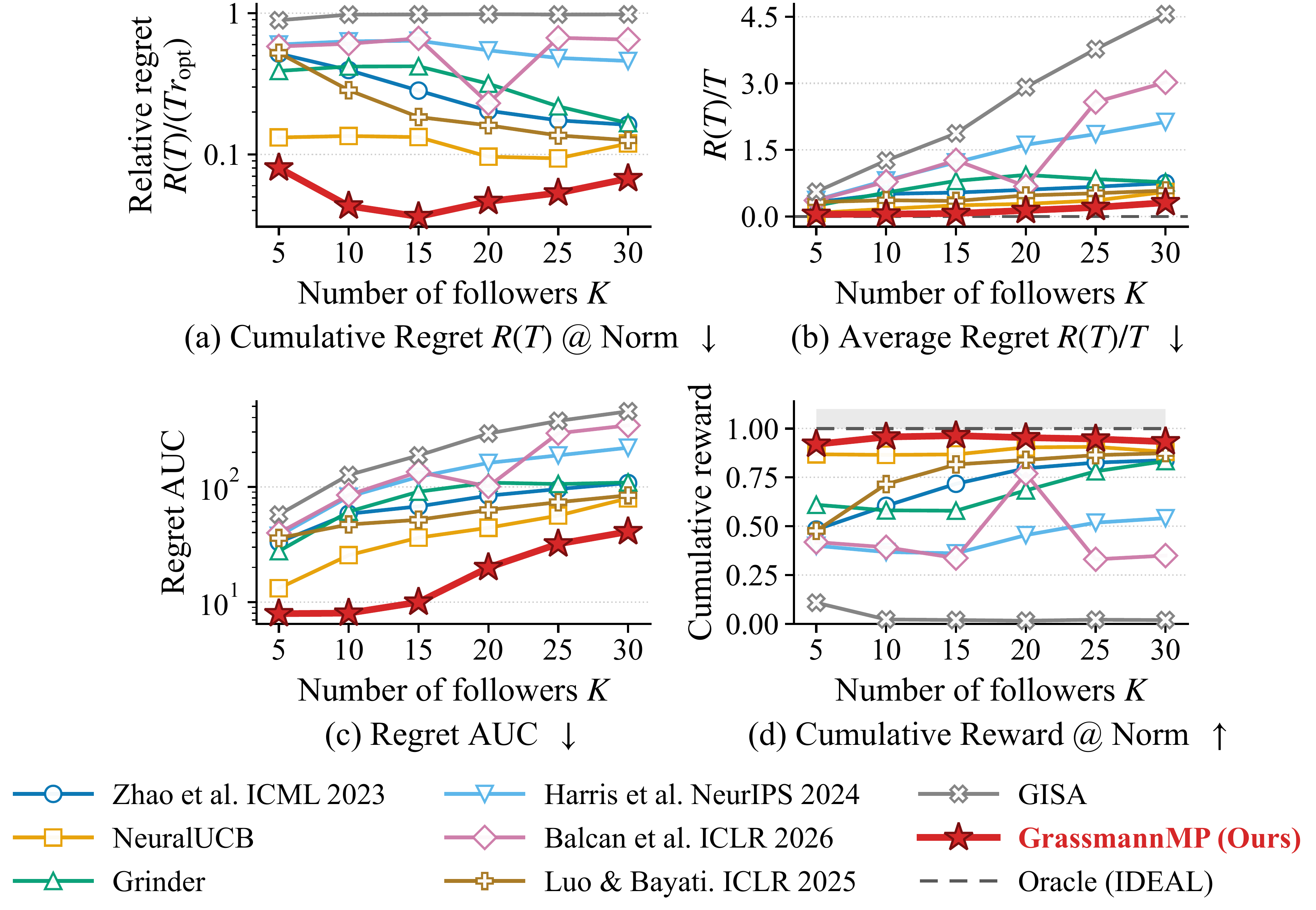}
    \caption{performance in the different number of followers $K\!\in\!\{5,10,15,20,25,30\}$ in the multiple player NPG setting.}
    \label{fig:differ-k-npg-res}
\end{figure}

Figure \ref{fig:differ-k-npg-res} illustrates the performance of the various methods across scenarios with different numbers of followers, and $r_{\mathrm{opt}}$ denotes the optimal single‑round leader reward aggregated over all $K$ followers, reflecting how much reward the algorithm has lost. 
Figure~\ref{fig:differ-k-npg-res}(a) demonstrates that the regret of \name relative to the optimal reward remains bounded below 10\% as K increases. As shown in Figure~\ref{fig:differ-k-npg-res}(b), our method attains the lowest cumulative regret and exhibits a markedly slower growth rate compared to the baselines \cite{GISA,Balcan-ICLR2026,Harris-NeurIPS2024}. Crucially, Figure~\ref{fig:differ-k-npg-res}(c) reveals that \name outperforms competing models by an order of magnitude in Regret AUC at K=15, with this advantage persisting alongside a noticeable deceleration in growth as K reaches 30. Finally, Figure~\ref{fig:differ-k-npg-res}(d) confirms that our model sustains the highest cumulative reward across all settings, achieving the global maximum at K=15 and maintaining robust stability under varying follower counts.
More detail can be found in Appendix \ref{app-sec:multi-followers} and \ref{app-sec:exp-vary-number-follower}.

\section{Related Works}\label{sec:related-work}
Our work connects to three research streams: Stackelberg game learning, low-rank linear bandits, and manifold-aware sequential decision making. We discuss each in turn.

\noindent\textbf{Stackelberg game learning.}
The literature has progressed from foundational sample-complexity results
\cite{conitzer2006computing, letchford2009learning, peng2019learning} to the modern
online no-regret formulation of \cite{balcan2015commitment} and its descendants,
including tight sample-complexity lower bounds for general-sum games
\cite{bai2021sample} and adversarial deception of a learning leader
\cite{birmpas2020optimally}. Closest to us, recent advances close the gap between
bandit and full-feedback regret in the contextual side-information setting
\cite{Balcan-ICLR2026, Harris-NeurIPS2024} and characterize the cooperative
omniscient-follower regime \cite{Zhao-ICML2023}; strategy-aware classification
\cite{Grinder} addresses an adjacent strategic-classification setting. All of these
assume a single follower, or a single sampled type, per round, whereas our leader
confronts $K$ heterogeneous followers in every round; the cross-follower
coalition geometry that \name exploits is therefore invisible to them.
Principal--multi-agent contracting \cite{guruganesh2024contracting} also couples one
principal to many agents, but studies mechanism design rather than online regret
minimization.

\noindent\textbf{Low-rank linear bandits.}
This stream replaces ambient-dimension regret with rank-dependent rates by imposing
structural assumptions on the unknown reward parameter \cite{jun2019bilinear,
lu2021low, jang2023online}. Two methodological differences distinguish \name. First,
the prior literature places the low-rank assumption on the action-feature matrix or
the unknown reward matrix, whereas \name posits low-rank structure in the
response matrix induced by heterogeneous followers. Second, the projector
$P(a)=V(a)V(a)^\top$ varies with the leader's action, so the bandit's effective
feature set lies on $\mathrm{Gr}(k,n)$ rather than a fixed low-dimensional vector
space. Its OFUL complexity nevertheless depends on the global projector-feature
span $d_\psi$, not only on the manifold's local dimension. NeuralUCB and geometry-aware linear bandits
\cite{NeuralUCB, Luo-Bayati-ICLR2025} extend the linear-bandit template along axes
orthogonal to our method.

\noindent\textbf{Manifold-aware online learning.}
This thread encompasses spectral bandits \cite{valko2014spectral, kocak2020spectral}
and Riemannian-flow Stackelberg representations \cite{GISA}. \name builds on the
offline flow of \cite{GISA} but departs from its spherical embedding by lifting the
response geometry to the Grassmannian of $k$-dimensional subspaces. The Grassmannian
is standard in offline subspace estimation and signal processing
\cite{edelman1998geometry, pimentel2015subspace, bendokat2024grassmann}; to the best
of our knowledge, \name is the first online Stackelberg learner to deploy this
geometry.

\section{Conclusion}\label{sec:conclusion}
We propose \name, which summarizes simultaneous follower responses by the
top-$k$ right-singular subspace of their stacked embedding and applies a
self-normalized linear bandit to the resulting projector. Under an exact
off-policy response oracle, a uniform spectral gap, exact projector-feature
realizability, and controlled action-optimization error, the regret is bounded
by Theorem~\ref{thm:main-regret} in terms of the global projector-feature span
$d_\psi\leq n(n+1)/2$; the local Grassmann dimension $k(n-k)$ does not
generically replace $d_\psi$. The reported NPG and $\mathbb R^1$ simulations
give favorable regret AUC.

\begin{acks}
We thank all the anonymous reviewers for their constructive comments. This work was supported by the National Natural Science Foundation of China (Grant Nos. 42275170,  42305170, 62402512, 42305166), the Science and Technology Innovation Program of Hunan Province (2022RC3070), and the Natural Science Foundation of Hunan Province (Grant No. 2023JJ40678).
\end{acks}

\bibliography{aaai2027}
\clearpage
\appendix
\onecolumn
\section{Notation}\label{app-sec:notation}

This appendix consolidates the mathematical notation introduced throughout the main text. Symbols are grouped by the section in which they first appear: general notation and the problem formulation in \sect{sec:preliminary}, the regularized-least-squares primitives in \sect{sec:rls}, and the manifold-specific symbols introduced in \sect{sec:method}.

\subsection{General Notation}\label{app-sec:notation-general}

\begin{xltabular}{\textwidth}{@{}l @{\hskip 2em} >{\raggedright\arraybackslash}X@{}}
\toprule
\textbf{Notation} & \textbf{Description} \\
\midrule
\endfirsthead
\toprule
\textbf{Notation} & \textbf{Description} \\
\midrule
\endhead
\midrule
\multicolumn{2}{r@{}}{\footnotesize\textit{Continued on next page}}\\
\endfoot
\bottomrule
\caption{General mathematical notation used throughout the paper.}
\label{tab:notation-general}\\
\endlastfoot
$\|\cdot\|$ & Euclidean 2-norm. \\
$\|x\|_{A}$ & Weighted 2-norm $\sqrt{x^\top A x}$ for a symmetric positive definite matrix $A$. \\
$\langle x,y\rangle$ & Euclidean inner product, $\langle x,y\rangle=x^\top y$. \\
$\lambda_{i}(V)$ & $i$-th eigenvalue of a symmetric matrix $V\in\mathbb{R}^{d\times d}$, with $\lambda_{1}(V)\geq\lambda_{2}(V)\geq\cdots\geq\lambda_{d}(V)$. \\
$I_{d}$ & $d\times d$ identity matrix. \\
$\mathcal{B}_{d}$ & Closed unit ball in $\mathbb{R}^{d}$, $\mathcal{B}_{d}=\{x\in\mathbb{R}^{d}:\|x\|\leq 1\}$. \\
$\mathbb{S}^{d-1}$ & Unit hypersphere in $\mathbb{R}^{d}$, $\mathbb{S}^{d-1}=\{x\in\mathbb{R}^{d}:\|x\|=1\}$. \\
$[N]$ & $\{1,2,\ldots,N\}$ for a positive integer $N$. \\
$\mathcal{O}(\cdot)$ & Big-O notation; suppresses problem-dependent constants. \\
$\tilde{\mathcal{O}}(\cdot)$ & Big-O notation that additionally suppresses polylogarithmic factors. \\
\end{xltabular}

\subsection{Problem Formulation}\label{app-sec:notation-problem}

\begin{xltabular}{\textwidth}{@{}l @{\hskip 2em} >{\raggedright\arraybackslash}X@{}}
\toprule
\textbf{Notation} & \textbf{Description} \\
\midrule
\endfirsthead
\toprule
\textbf{Notation} & \textbf{Description} \\
\midrule
\endhead
\midrule
\multicolumn{2}{r@{}}{\footnotesize\textit{Continued on next page}}\\
\endfoot
\bottomrule
\caption{Notation for the multi-player Stackelberg problem formulation in \sect{sec:preliminary}.}
\label{tab:notation-problem}\\
\endlastfoot
$T\in\mathbb{N}$ & Total horizon. \\
$K\in\mathbb{N}$ & Number of heterogeneous followers committing in every round. \\
$j\in[K]$ & Follower index. \\
$\mathcal{A}\subset\mathbb{R}^{d_{a}}$ & Leader's compact action set. \\
$\mathcal{B}\subset\mathbb{R}^{d_{b}}$ & Common follower action set, compact. \\
$D_{\mathcal{A}},D_{\mathcal{B}}$ & Diameters of $\mathcal{A}$ and $\mathcal{B}$, respectively (Assumption~\ref{assump:bounded-action-sets}). \\
$a_{t}\in\mathcal{A}$ & Leader's action at round $t$. \\
$\theta_{j}\in\Theta$ & Private utility parameter (type) of follower $j$, unknown to the leader. \\
$u_{j}(\cdot,\cdot\,;\theta_{j})$ & Utility function of follower $j$, $\mathcal{A}\times\mathcal{B}\to\mathbb{R}$, strictly concave in its second argument (Assumption~\ref{assump:br-regularity}). \\
$b_{j}(a)$ & Deterministic single-valued best-response of follower $j$ to leader action $a$. \\
$\mathbf{b}(a)$ & Joint follower response $(b_{1}(a),\ldots,b_{K}(a))\in\mathcal{B}^{K}$. \\
$f$ & Leader's per-follower stage payoff $\mathcal{A}\times\mathcal{B}\to\mathbb{R}$, with $|f|\leq R_{\max}$. \\
$R_{\max}$ & Uniform upper bound on the magnitude of $f$. \\
$r_{t}$ & Leader's noisy observed reward, $r_{t}=\sum_{j=1}^{K}f(a_{t},b_{j}(a_{t}))+\xi_{t}$. \\
$\xi_{t}$ & Mean-zero $\sigma$-sub-Gaussian noise (Assumption~\ref{assump:noise}). \\
$\sigma$ & Sub-Gaussian variance proxy. \\
$\bar r(a)$ & Conditional-expected reward, $\bar r(a)=\mathbb{E}[r_{t}\mid a_{t}=a]=\sum_{j=1}^{K}f(a,b_{j}(a))$. \\
$a^{\star}$ & Per-round optimal leader action, $a^{\star}=\arg\max_{a\in\mathcal{A}}\bar r(a)$. \\
$r^{\star}$ & $r^{\star}=\bar r(a^{\star})$. \\
$\mathcal{F}_{t}$ & $\sigma$-algebra of history through round $t$, $\mathcal{F}_{t}=\sigma(a_{1},r_{1},\ldots,a_{t},r_{t})$. \\
$R(T)$ & Cumulative expected regret, $R(T)=\sum_{t=1}^{T}(r^{\star}-\bar r(a_{t}))$. \\
$\theta^{\star}$ & Leader parameter (Assumption~\ref{assump:bounded-parameter})\\
$S$ & Known upper bound on $\|\theta^{\star}\|$ (Assumption~\ref{assump:bounded-parameter}). \\
$L_{b}$ & Lipschitz constant of $b_{j}(\cdot)$, uniform over $j\in[K]$ (Assumption~\ref{assump:br-regularity}). \\
\end{xltabular}

\subsection{Regularized Least Squares}\label{app-sec:notation-rls}

\begin{xltabular}{\textwidth}{@{}l @{\hskip 2em} >{\raggedright\arraybackslash}X@{}}
\toprule
\textbf{Notation} & \textbf{Description} \\
\midrule
\endfirsthead
\toprule
\textbf{Notation} & \textbf{Description} \\
\midrule
\endhead
\midrule
\multicolumn{2}{r@{}}{\footnotesize\textit{Continued on next page}}\\
\endfoot
\bottomrule
\caption{Notation for the regularized least-squares (RLS) primitives in \sect{sec:rls}.}
\label{tab:notation-rls}\\
\endlastfoot
$x_{s}\in\mathbb{R}^{d}$ & Generic feature vector at round $s$ (instantiated as the projector feature $\psi(a_{s})$ in \sect{sec:method}). \\
$d$ & Feature dimension; instantiated as $d=n^{2}$ in \sect{sec:method}. \\
$\delta\in(0,1)$ & High-probability confidence level. \\
$\lambda>0$ & Ridge regularization parameter. \\
$V_{t}$ & Pre-round regularized covariance, $V_{t}=\lambda I_{d}+\sum_{s=1}^{t-1}x_{s}x_{s}^{\top}$. \\
$\hat\theta_{t}$ & Pre-round RLS estimator, $\hat\theta_{t}=V_{t}^{-1}\sum_{s=1}^{t-1}x_{s}r_{s}$. \\
$\beta_{t,\delta,\lambda}^{\mathrm{RLS}}$ & RLS confidence radius (\eqn{eq:beta_rls}). \\
$\mathcal{E}_{t,\delta,\lambda}^{\mathrm{RLS}}$ & RLS confidence ellipsoid (Definition~\ref{def:rls-ellipsoid}). \\
\end{xltabular}

\subsection{Manifold-Specific Notation}\label{app-sec:notation-method}

\begin{xltabular}{\textwidth}{@{}l @{\hskip 2em} >{\raggedright\arraybackslash}X@{}}
\toprule
\textbf{Notation} & \textbf{Description} \\
\midrule
\endfirsthead
\toprule
\textbf{Notation} & \textbf{Description} \\
\midrule
\endhead
\midrule
\multicolumn{2}{r@{}}{\footnotesize\textit{Continued on next page}}\\
\endfoot
\bottomrule
\caption{Manifold-specific notation introduced in \sect{sec:method}.}
\label{tab:notation-manifold}\\
\endlastfoot
$n$ & Ambient embedding dimension. \\
$k$ & Coalition rank, $k\leq\min(K,n)$. \\
$\mathrm{Gr}(k,n)$ & Grassmann manifold of $k$-dimensional subspaces of $\mathbb{R}^{n}$; intrinsic dimension $k(n-k)$. \\
$\mathcal{V}_{k}(\mathbb{R}^{n})$ & Stiefel manifold of orthonormal $k$-frames in $\mathbb{R}^{n}$. \\
$M_{\phi}$ & normalizing flow, $M_{\phi}:\mathcal{A}\times\mathcal{B}\to\mathbb{S}^{n-1}$. \\
$m_{j}(a)$ & Embedded follower response, $m_{j}(a)=M_{\phi}(a,b_{j}(a))\in\mathbb{S}^{n-1}$. \\
$M_{K}(a)$ & Stacked response matrix in $\mathbb{R}^{K\times n}$ with rows $m_{j}(a)^{\top}$. \\
$V(a)$ & Top-$k$ right singular vectors of $M_{K}(a)$, in $\mathbb{R}^{n\times k}$. \\
$P(a)$ & Rank-$k$ orthogonal projector, $P(a)=V(a)V(a)^{\top}$. \\
$\psi(a)$ & Grassmann subspace feature, $\psi(a)=\mathrm{vec}(P(a))\in\mathbb{R}^{n^{2}}$. \\
$\gamma$ & Uniform gap $\sigma_k(M_K(a))-\sigma_{k+1}(M_K(a))$ in Assumption~\ref{assump:spectral-gap}. \\
$\mathcal L_\psi$ & Global linear span $\operatorname{span}\{\psi(a):a\in\mathcal A\}$. \\
$d_\psi$ & Dimension of $\mathcal L_\psi$; $d_\psi\leq n(n+1)/2$ but need not be bounded by $k(n-k)$. \\
$d_{\mathrm{Gr}}(P,P')$ & Principal-angle (geodesic) distance on $\mathrm{Gr}(k,n)$. \\
$\Phi$ & Stiefel-to-projection-feature surjection, $\Phi:V\mapsto\mathrm{vec}(VV^{\top})$. \\
$\mathcal{M}$ & Image of $\Phi$ in $\mathbb{R}^{n^{2}}$, the projection-feature submanifold $\{\mathrm{vec}(P):P\in\mathrm{Gr}(k,n)\}$; smoothly embedded with $\dim\mathcal{M}=k(n-k)$ (Lemma~\ref{lem:stiefel-chart}). \\
$T_{P_0}\mathcal{M}$ & Tangent space to $\mathcal{M}$ at $P_0=V_0V_0^{\top}\in\mathcal{M}$. \\
$L$ & Lipschitz constant of the conditional-expected reward $\bar r$ on $\mathrm{Gr}(k,n)$ under $d_{\mathrm{Gr}}$ (Assumption~\ref{assump:lipschitz-grassmann}). \\
$D_t$ & Log-determinant bound $d_\psi\log(1+(t-1)k/(\lambda d_\psi))$. \\
$\beta_t$ & Projector-feature confidence radius $\sigma\sqrt{D_t+2\log(1/\delta)}+\sqrt\lambda S$. \\
$\eta_t$ & Additive suboptimality in maximizing the round-$t$ UCB objective. \\
$c_{\lambda,k}$ & Elliptical-potential scale $\max\{1,k/\lambda\}$. \\
\end{xltabular}

\section{Supplement to Method}\label{app-sec:supp2method}

This appendix gives full pseudocode, proves the two geometric lemmas, the linear-span determinant lemma, and the regret theorem, and separates representation-level comparisons from guarantees that require different feedback. It also explains why the intrinsic dimension $k(n-k)$ cannot replace the global linear-span dimension $d_\psi$ in a generic OFUL analysis.

\subsection{The Validity of Assumptions and Propositions}\label{app-sec:assumptions-validity}
Assumption~\ref{assump:noise} licenses self-normalized concentration, Assumption~\ref{assump:spectral-gap} makes the top-$k$ projector unique and stable, and Assumption~\ref{assump:realizability} fixes $\bar r(a)=\langle\theta^\star,\psi(a)\rangle$. The last assumption is strong: since $\psi(a)$ retains only a subspace, actions with the same projector must have the same expected reward even if their singular values or follower-specific responses differ. Assumptions~\ref{assump:br-regularity} and \ref{assump:lipschitz-grassmann} describe response and geometric regularity but are not used to replace $d_\psi$ by intrinsic dimension in Theorem~\ref{thm:main-regret}.

Propositions~\ref{prop:rls-concentration} and \ref{prop:elliptical-potential} are standard primitives. Lemma~\ref{lem:effective-dim} sharpens the ambient $n^2$ count only to the global span dimension $d_\psi\leq n(n+1)/2$ by exploiting symmetry of the projectors.

\subsection{Algorithm Pseudocode and Implementation Details}\label{app-sec:algorithm-pseudocode}

We present the full pseudocode for \name in Algorithm~\ref{alg:grassmannmp}. The algorithm follows the standard linear-UCB template, instantiated on the Grassmann projector feature $\psi(\cdot)$ defined in \eqn{eq:projector-feature}.

\begin{algorithm}[H]
\caption{\name}\label{alg:grassmannmp}
\KwIn{Candidate-action routine, flow $M_\phi$, response oracle $\mathsf O_{\rm br}$, coalition rank $k$, regularizer $\lambda>0$, confidence $\delta$, horizon $T$, parameter bound $S$, and $d_\psi$ (or a certified upper bound).}
\KwOut{Action sequence $(a_1,\ldots,a_T)$.}
Initialize $V_1\leftarrow\lambda I_{n^{2}}$, $\hat\theta_1\leftarrow\mathbf{0}\in\mathbb{R}^{n^{2}}$\;
\For{$t=1,2,\ldots,T$}{
  Obtain the round-$t$ candidate set $\mathcal C_t\subseteq\mathcal A$\;
  \For{each candidate action $a\in\mathcal{C}_t$}{
    \For{$j=1,\ldots,K$}{$b_j(a)\leftarrow\mathsf O_{\rm br}(a,j)$; $m_j(a)\leftarrow M_\phi(a,b_j(a))$\;}
    Stack $M_K(a)\leftarrow[m_1(a)^{\top};\ldots;m_K(a)^{\top}]\in\mathbb{R}^{K\times n}$\;
    Compute thin SVD $M_K(a)=U(a)\,\Sigma(a)\,V(a)^{\top}$ and take the top-$k$ right singular vectors $V(a)\in\mathbb{R}^{n\times k}$\;
    $\psi(a)\leftarrow\mathrm{vec}\bigl(V(a)V(a)^{\top}\bigr)$\;
  }
  $D_t\leftarrow d_\psi\log(1+(t-1)k/(\lambda d_\psi))$ and $\beta_t\leftarrow\sigma\sqrt{D_t+2\log(1/\delta)}+\sqrt{\lambda}S$\;
  $U_t(a)\leftarrow\langle\hat\theta_t,\psi(a)\rangle+\beta_t\|\psi(a)\|_{V_t^{-1}}$\;
  Select $a_t\in\mathcal C_t$ so that $U_t(a_t)\geq\sup_{a\in\mathcal A}U_t(a)-\eta_t$\;
  Observe noisy reward $r_t=\sum_{j=1}^{K}f(a_t,b_j(a_t))+\xi_t$\;
  $V_{t+1}\leftarrow V_t+\psi(a_t)\psi(a_t)^{\top}$ (Sherman-Morrison rank-one update of $V_t^{-1}$)\;
  $\hat\theta_{t+1}\leftarrow V_{t+1}^{-1}\bigl(V_t\,\hat\theta_t+\psi(a_t)\,r_t\bigr)$\;
}
\end{algorithm}

\textbf{Per-round computational and query cost.} With $|\mathcal C_t|=m$, feature construction uses exactly $mK$ off-policy response-oracle calls and $m$ flow evaluations per follower. The $m$ thin SVDs cost $\mathcal{O}(mKn\min(K,n))$. A dense Sherman--Morrison update in the $n^2$-dimensional lifted space costs $\mathcal{O}(n^4)$, and $m$ dense Mahalanobis evaluations cost $\mathcal{O}(mn^4)$. These costs are separate from the horizon $T$, which counts only committed reward observations.

\textbf{Optimization and hyperparameters.} In the reported finite-grid experiments, enumerating the grid gives $\eta_t=0$ relative to that grid. If the benchmark remains the continuous $\mathcal A$, its discretization gap is part of $\eta_t$. A one-step gradient heuristic has no automatic guarantee: Theorem~\ref{thm:main-regret} applies only when the resulting $\sum_t\eta_t$ is controlled. The reported ranks are fixed hyperparameters; adaptive rank selection would additionally require proving spectral-gap and changing-feature control.

\subsection{Proof of Lemma~\ref{lem:stiefel-chart} (Stiefel Parametrization and Intrinsic Dimension)}\label{app-sec:proof-stiefel}

We prove that the projection-feature manifold $\mathcal{M}=\{\mathrm{vec}(VV^{\top}):V\in\mathcal{V}_k(\mathbb{R}^{n})\}$ is a smoothly embedded submanifold of $\mathbb{R}^{n^{2}}$ with $\dim\mathcal{M}=k(n-k)$, and admits a chart locally bi-Lipschitz to $\mathbb{R}^{k(n-k)}$.

\textbf{Step 1 (Tangent space of $\mathcal{V}_k$).} Differentiating the constraint $V^{\top}V=I_k$ at $V_0\in\mathcal{V}_k(\mathbb{R}^{n})$ along a curve $V(\epsilon)=V_0+\epsilon E+O(\epsilon^{2})$ yields $V_0^{\top}E+E^{\top}V_0=0$, so
\begin{equation*}
T_{V_0}\mathcal{V}_k\;=\;\{E\in\mathbb{R}^{n\times k}:V_0^{\top}E+E^{\top}V_0=0\},\qquad\dim T_{V_0}\mathcal{V}_k\;=\;nk-\tfrac{k(k+1)}{2}.
\end{equation*}

\textbf{Step 2 (Vertical/horizontal split).} Pick an orthonormal completion $V_{0,\perp}\in\mathbb{R}^{n\times(n-k)}$ such that $[V_0\ \ V_{0,\perp}]\in\mathrm{O}(n)$, and decompose any $E\in T_{V_0}\mathcal{V}_k$ uniquely as $E=V_0 A+V_{0,\perp}B$ with $A\in\mathbb{R}^{k\times k}$ and $B\in\mathbb{R}^{(n-k)\times k}$. The constraint $V_0^{\top}E+E^{\top}V_0=0$ reduces to $A+A^{\top}=0$, that is, $A\in\mathrm{Skew}(k)$. Hence
\begin{equation*}
T_{V_0}\mathcal{V}_k\;=\;\mathcal{T}_{\mathrm{vert}}\oplus\mathcal{T}_{\mathrm{hor}},\quad\mathcal{T}_{\mathrm{vert}}=\{V_0 A:A\in\mathrm{Skew}(k)\},\;\;\mathcal{T}_{\mathrm{hor}}=\{V_{0,\perp}B:B\in\mathbb{R}^{(n-k)\times k}\},
\end{equation*}
with $\dim\mathcal{T}_{\mathrm{vert}}=k(k-1)/2$ and $\dim\mathcal{T}_{\mathrm{hor}}=k(n-k)$.

\textbf{Step 3 (Differential of $\Phi$).} Linearizing $\Phi(V)=\mathrm{vec}(VV^{\top})$ at $V_0$ gives
$
d\Phi_{V_0}[E]=\mathrm{vec}\bigl(EV_0^{\top}+V_0E^{\top}\bigr).
$

\textbf{Step 4 (Vertical kernel).} For $E=V_0 A$ with $A\in\mathrm{Skew}(k)$,
$
EV_0^{\top}+V_0E^{\top}=V_0AV_0^{\top}+V_0A^{\top}V_0^{\top}=V_0(A+A^{\top})V_0^{\top}=0,
$
so $\mathcal{T}_{\mathrm{vert}}\subseteq\ker d\Phi_{V_0}$.

\textbf{Step 5 (Horizontal injectivity).} For $E=V_{0,\perp}B$,
$
EV_0^{\top}+V_0E^{\top}=V_{0,\perp}BV_0^{\top}+V_0B^{\top}V_{0,\perp}^{\top}.
$
Multiplying on the left by $V_0^{\top}$ and on the right by $V_{0,\perp}$ recovers $V_0^{\top}\bigl(EV_0^{\top}+V_0E^{\top}\bigr)V_{0,\perp}=B^{\top}$, so the map $B\mapsto d\Phi_{V_0}[V_{0,\perp}B]$ is injective with image of dimension $k(n-k)$.

\textbf{Step 6 (Constant-rank theorem and explicit chart).} Combining Steps~4 and~5, $\mathrm{rank}\,d\Phi_{V_0}=k(n-k)$ at every $V_0\in\mathcal{V}_k(\mathbb{R}^{n})$, and this rank is independent of $V_0$. Together with the surjectivity of $\Phi$ onto $\mathcal{M}$ (every $P\in\mathrm{Gr}(k,n)$ admits an SVD basis $V$), the constant-rank theorem implies that $\mathcal{M}$ is a smoothly embedded submanifold of $\mathbb{R}^{n^{2}}$ with $\dim\mathcal{M}=k(n-k)$. The explicit Stiefel chart
\begin{equation}\label{eq:stiefel-chart}
\varphi_{V_0}(B)\;:=\;\Phi\!\Bigl((V_0+V_{0,\perp}B)(I_k+B^{\top}B)^{-1/2}\Bigr),\quad B\in\mathbb{R}^{(n-k)\times k},
\end{equation}
is smooth in $B$, satisfies $\varphi_{V_0}(0)=\mathrm{vec}(P_0)$, and has $D\varphi_{V_0}(0)$ injective of rank $k(n-k)$. By the inverse function theorem, $\varphi_{V_0}$ is a diffeomorphism on a neighbourhood of $B=0$, locally bi-Lipschitz to $\mathbb{R}^{k(n-k)}$ with linear constant $c_{\mathrm{Lip}}>0$ and second-order constant $C_{\mathcal{M}}>0$. \hfill$\square$

The vertical/horizontal split of Step~2 coincides with the principal-bundle splitting of $\mathcal{V}_k\to\mathrm{Gr}(k,n)$ identified by Edelman, Arias, and Smith \cite{edelman1998geometry}.

\textbf{Remark (orbit-counting verification).} Rank-$k$ symmetric idempotents form a single $\mathrm{O}(n)$-orbit under conjugation $P\mapsto QPQ^{\top}$, with stabilizer $\mathrm{O}(k)\times\mathrm{O}(n-k)$. The orbit dimension equals
$
\dim\mathrm{O}(n)-\dim\bigl(\mathrm{O}(k)\times\mathrm{O}(n-k)\bigr)=\tfrac{n(n-1)}{2}-\tfrac{k(k-1)}{2}-\tfrac{(n-k)(n-k-1)}{2}=k(n-k),
$
in agreement with the chart-based count.

\subsection{Proof of Lemma~\ref{lem:principal-angle} (Principal-Angle Metric)}\label{app-sec:proof-angle}

We verify the metric axioms for $d_{\mathrm{Gr}}$ and identify it with the geodesic distance under the canonical $\mathrm{O}(n)$-invariant Riemannian metric on $\mathrm{Gr}(k,n)$.

\textbf{Symmetry and identity of indiscernibles.} The principal angles $\{\theta_i\}_{i=1}^{k}$ are invariant under the swap $(V_P,V_Q)\leftrightarrow(V_Q,V_P)$ since $\sigma_i(V_P^{\top}V_Q)=\sigma_i\bigl((V_P^{\top}V_Q)^{\top}\bigr)$, hence $d_{\mathrm{Gr}}(P,Q)=d_{\mathrm{Gr}}(Q,P)$. Moreover $d_{\mathrm{Gr}}(P,Q)=0$ iff every $\theta_i=0$ iff every singular value $\sigma_i(V_P^{\top}V_Q)=1$ iff $V_P^{\top}V_Q$ is orthogonal iff $\mathrm{range}(V_P)=\mathrm{range}(V_Q)$, that is $P=Q$.

\textbf{Triangle inequality and geodesic identification.} Under the identification $\mathrm{Gr}(k,n)\cong\mathrm{O}(n)/(\mathrm{O}(k)\times\mathrm{O}(n-k))$, the unique-up-to-scaling $\mathrm{O}(n)$-invariant Riemannian metric induces geodesics whose length is exactly $\bigl(\sum_{i=1}^{k}\theta_i^{2}\bigr)^{1/2}$ (\cite{edelman1998geometry}). The triangle inequality on $d_{\mathrm{Gr}}$ inherits from the geodesic concatenation property of the Riemannian distance. \hfill$\square$

\subsection{Proof of Lemma~\ref{lem:effective-dim} (Linear-Span Determinant and Confidence Radius)}\label{app-sec:proof-effective-dim}

Stack the features observed before round $t$ into
$X_t\in\mathbb R^{(t-1)\times n^2}$, whose $s$th row is
$\psi(a_s)^\top$. Because every row lies in $\mathcal L_\psi$,
\[
\operatorname{rank}(X_t^\top X_t)\leq d_\psi.
\]
Let $\mu_1,\ldots,\mu_r>0$ be the nonzero eigenvalues of
$X_t^\top X_t$, where $r\leq d_\psi$. Since every rank-$k$
projector has squared Frobenius norm $k$,
\[
\sum_{i=1}^r\mu_i
=\operatorname{tr}(X_t^\top X_t)
=\sum_{s=1}^{t-1}\|\psi(a_s)\|^2
=(t-1)k.
\]
The $n^2-r$ orthogonal directions contribute unit eigenvalues to
$V_t/\lambda I_{n^2}$. Hence, by concavity of $\log(1+x)$ and
AM--GM,
\begin{align*}
\log\det(V_t/\lambda I_{n^2})
&=\sum_{i=1}^r\log(1+\mu_i/\lambda)\\
&\leq r\log\!\left(1+\frac{(t-1)k}{\lambda r}\right)\\
&\leq d_\psi\log\!\left(1+\frac{(t-1)k}{\lambda d_\psi}\right)
=D_t.
\end{align*}
The last inequality follows because
$q\mapsto q\log(1+c/q)$ is nondecreasing for $q>0$ and $c\geq0$.

Proposition~\ref{prop:rls-concentration} then gives, simultaneously
for all $t\geq1$ on an event of probability at least $1-\delta$,
\begin{align*}
\|\hat\theta_t-\theta^\star\|_{V_t}
&\leq \sigma\sqrt{\log\det(V_t/\lambda I_{n^2})
2\log(1/\delta)}+\sqrt\lambda S\\
&\leq \sigma\sqrt{D_t+2\log(1/\delta)}+\sqrt\lambda S
=\beta_t.
\end{align*}
This argument uses the global linear span of the observed feature family.
A local chart or a manifold covering does not imply a bound on
$\operatorname{rank}(X_t)$, because curved points from different locations can
span many more ambient directions than the tangent dimension. \hfill$\square$

\subsection{Per-Follower-Independent Strawman}\label{app-sec:strawman-derivation}

This construction is informative only after its feedback requirements are made
explicit. A separate estimator for follower $j$ needs the component reward
$r_s^{(j)}$, whereas the protocol in \eqn{eq:reward} reveals only their noisy
sum. Granting this additional feedback, define
\[
d_j:=\dim\operatorname{span}\{m_j(a):a\in\mathcal A\}\leq n.
\]
Applying the same determinant calculation as Lemma~\ref{lem:effective-dim}
with $\|m_j(a)\|=1$ gives
\[
D_{j,t}=d_j\log\!\left(1+\frac{t-1}{\lambda d_j}\right),
\quad
\beta_{j,t}=\sigma_j\sqrt{D_{j,t}+2\log(K/\delta)}
+\sqrt\lambda S_j.
\]
Summing the $K$ confidence-width bounds yields an order
$\widetilde{\mathcal O}((\sum_jd_j)\sqrt T)$ guarantee for fixed scales,
at worst $\widetilde{\mathcal O}(Kn\sqrt T)$. The earlier
$\widetilde{\mathcal O}(K\sqrt{nT})$ expression omitted one
$\sqrt{d_j}$ factor from the confidence radius.

The concatenated representation
$\Xi(a)=[m_1(a);\ldots;m_K(a)]\in\mathbb R^{Kn}$ shares the aggregate-reward
feedback model if
$\bar r(a)=\langle\vartheta^\star,\Xi(a)\rangle$. Let
$d_{\rm cat}:=\dim\operatorname{span}\{\Xi(a):a\in\mathcal A\}\leq Kn$.
Because $\|\Xi(a)\|^2=K$, its direct OFUL quantities are
\[
D_t^{\rm cat}=d_{\rm cat}\log\!\left(
1+\frac{(t-1)K}{\lambda d_{\rm cat}}\right),\qquad
c_{\lambda,K}=\max\{1,K/\lambda\},
\]
and its regret has the same form as Theorem~\ref{thm:main-regret} with
$(d_\psi,k,S)$ replaced by $(d_{\rm cat},K,S_{\rm cat})$.
Therefore a valid comparison is between $d_\psi$ and $d_{\rm cat}$ together
with their respective feature and parameter scales. Neither
$d_\psi<d_{\rm cat}$ nor a multiplicative improvement follows solely from
$k(n-k)<Kn$.

\subsection{Proof of Theorem~\ref{thm:main-regret} (Main Regret Bound)}\label{app-sec:proof-main-regret}

Work on the simultaneous confidence event of
Lemma~\ref{lem:effective-dim}. For
\[
U_t(a)=\langle\hat\theta_t,\psi(a)\rangle
+\beta_t\|\psi(a)\|_{V_t^{-1}},
\]
confidence and the $\eta_t$-approximate maximization condition imply
\begin{align*}
\bar r(a^\star)
&=\langle\theta^\star,\psi(a^\star)\rangle\\
&\leq U_t(a^\star)
\leq \sup_{a\in\mathcal A}U_t(a)
\leq U_t(a_t)+\eta_t.
\end{align*}
The other side of the same confidence inequality gives
\[
\bar r(a_t)=\langle\theta^\star,\psi(a_t)\rangle
\geq \langle\hat\theta_t,\psi(a_t)\rangle
-\beta_t\|\psi(a_t)\|_{V_t^{-1}}.
\]
Subtracting,
\[
\bar r(a^\star)-\bar r(a_t)
\leq2\beta_t\|\psi(a_t)\|_{V_t^{-1}}+\eta_t.
\]
Because $D_t$ and $\beta_t$ are nondecreasing, Cauchy--Schwarz yields
\begin{align*}
R(T)
&\leq2\beta_T\sqrt{T
\sum_{t=1}^T\|\psi(a_t)\|_{V_t^{-1}}^2}
+\sum_{t=1}^T\eta_t.
\end{align*}
Here $\|\psi(a_t)\|^2=k$ and $V_t\succeq\lambda I$, so
$\|\psi(a_t)\|_{V_t^{-1}}^2\leq k/\lambda$.
Proposition~\ref{prop:elliptical-potential} therefore gives
\[
\sum_{t=1}^T\|\psi(a_t)\|_{V_t^{-1}}^2
\leq2c_{\lambda,k}
\log\det(V_{T+1}/\lambda I_{n^2})
\leq2c_{\lambda,k}D_{T+1}.
\]
Substitution proves
\[
R(T)\leq2\beta_T\sqrt{2c_{\lambda,k}T D_{T+1}}
+\sum_{t=1}^T\eta_t.
\]
Since both $\beta_T$ and $\sqrt{D_{T+1}}$ contain a
$\sqrt{d_\psi}$ factor in the noise-dominated regime, the corresponding
worst-case dependence is
$\widetilde{\mathcal O}(d_\psi\sqrt T)$, not
$\widetilde{\mathcal O}(\sqrt{d_\psi T})$. \hfill$\square$

\subsection{Why No Matching Lower Bound Is Claimed}\label{app-sec:proof-lower-bound}

The earlier lower-bound argument is not valid for the model stated in the
main text. First, its proposed ``concrete'' reduction used $K=1$ while
retaining arbitrary $k$; however $k\leq\min(K,n)$ then forces $k=1$.
Second, it replaced the realizable feature
$\psi(a)=\operatorname{vec}(P(a))$ by the local chart coordinate
$\operatorname{vec}(B(a))$. A bi-Lipschitz chart is nonlinear, so a reward
linear in $B(a)$ need not be linear in $\psi(a)$ as required by
Assumption~\ref{assump:realizability}. Third, a Lipschitz upper bound on reward
differences does not supply the separated optima required by the proposed
Fano reduction. No nondegenerate $K\geq2$ follower utilities satisfying all
these properties were constructed. We therefore remove the minimax claim.

The following elementary example also shows why intrinsic dimension cannot
justify such a claim. For $k=1$, let
$P_v=vv^\top$ for $v\in\mathbb S^{n-1}$. Then
\[
E_{ii}=P_{e_i},\qquad
E_{ij}+E_{ji}
=2P_{(e_i+e_j)/\sqrt2}-P_{e_i}-P_{e_j}\quad(i<j).
\]
These matrices form a basis of the symmetric matrices, so
\[
\operatorname{span}\{P_v:v\in\mathbb S^{n-1}\}
=\operatorname{Sym}(n),\qquad
d_\psi=\frac{n(n+1)}2.
\]
Yet $\mathrm{Gr}(1,n)$ has intrinsic dimension $n-1$. Thus a curved
projector family of small local dimension can have a much larger global
linear span. Establishing a lower bound for the multi-follower problem would
require an explicit action set, follower utilities, response oracle, and
parameter class that preserve the paper's feature representation; this is
left open.

\subsection{Special Regimes and Edge Cases}\label{app-sec:special-regimes}

\textbf{$K=1$.} Then $k=1$ and $P(a)=m_1(a)m_1(a)^\top$ records the
response direction but identifies $m_1$ and $-m_1$. This is not the same
feature as the spherical embedding used by GISA. As the counterexample in
\sectapp{app-sec:proof-lower-bound} shows, the worst-case projector span has
dimension $n(n+1)/2$, so Theorem~\ref{thm:main-regret} does not recover a
$\sqrt{nT}$ rate merely by setting $K=k=1$.

\textbf{$K>n$ regime.} The rank is capped at $n$. If $k=n$, then
$P(a)=I_n$ and $d_\psi=1$; exact realizability consequently forces
$\bar r(a)$ to be constant. If rewards vary, Assumption~\ref{assump:realizability}
fails and Theorem~\ref{thm:main-regret} does not apply. For $k<n$, the theorem
continues to depend on the action-induced $d_\psi$, not on $k(n-k)$.

\textbf{Adaptive rank selection.} Per-round selection of the coalition rank $k_t$ from the singular-value gap of $M_K(a_t)$ would adapt to the true effective rank of the response matrix. The standard challenge is controlling the additional uncertainty introduced by an estimated rank; the techniques of Jun et.al \cite{jun2019bilinear} for low-rank matrix bandits could be adapted here. We leave this analysis to future work.

\textbf{Adversarial-follower regime.} Theorem~\ref{thm:main-regret} assumes that follower types $\{\theta_j\}_{j\in[K]}$ are fixed across rounds. The adversarial-follower regime, where types are chosen adversarially each round (subject to bounded variation), would require an additional dynamic-regret analysis; this is a natural extension and is left as future work.

\subsection{Comparison to Alternative Analytical Routes}\label{app-sec:alt-routes}

Metric covering numbers of $\mathrm{Gr}(k,n)$ do scale with exponent
$k(n-k)$ \cite{edelman1998geometry}. A Lipschitz continuum-armed bandit
analysis could potentially exploit that metric entropy, but it would be a
different algorithm and proof; it does not bound the log determinant of the
linear projector features used here.

For the projector kernel
$K(a,a')=\langle\psi(a),\psi(a')\rangle$, the finite-dimensional kernel rank
is the dimension of the feature span, namely $d_\psi$, rather than the
manifold's tangent dimension. Its information-gain bound therefore has the
same $d_\psi\log(1+Tk/(\lambda d_\psi))$ dependence as
Lemma~\ref{lem:effective-dim}. The rank--trace proof is preferred because it
states exactly the quantity controlled by the current algorithm without
introducing an unjustified intrinsic-dimension substitution.

\section{Experimental Settings}\label{app-sec:exp-set}

\subsection{Evaluation Metrics}\label{app-sec:evaluaion-metric}
We report final cumulative regret $R(T)$, final average regret $R(T)/T$, Regret AUC
\[
\mathrm{AUC}_R:=\frac1T\sum_{t=1}^T R(t),
\]
and final cumulative reward. 
We also reproduce the artifact's cross-follower
reward-variance statistic as a descriptive dispersion measure. 

\subsection{Backbone and Baseline}\label{app-sec:backbone-and-baseline}
\begin{itemize}
\item \textbf{NeuralUCB}~\cite{NeuralUCB} replaces the linear regressor of contextual bandits with an over-parameterized neural network and constructs an upper confidence bound from the empirical neural-tangent kernel of the trained network, integrating modern deep representations into the optimism principle to handle nonlinear reward landscapes that violate the linearity assumption of standard linear-bandit estimators. We adapt it to the Stackelberg setting by feeding the bipartite leader-follower embedding as the context vector and running per-round gradient updates against the observed leader reward.
\item \textbf{Grinder}~\cite{Grinder} learns strategy-aware linear classifiers in the strategic-classification setting where agents manipulate their features in response to the deployed model, addressing the resulting endogenous distribution shift through an adversarially-aware regret minimizer that anticipates rather than reacts to follower deviations. We map its strategy-aware loss onto the multi-follower Stackelberg objective by treating each heterogeneous follower as a strategic agent whose best-response shifts with the leader's deployed action.
\item \textbf{Zhao et al.}~\cite{Zhao-ICML2023} formulate online Stackelberg learning with an omniscient cooperative follower that knows the shared reward function exactly, providing per-instance UCB schemes whose regret ranges from $\mathcal{O}(\log^{2}T)$ in the imitation regime to $\tilde{\mathcal{O}}(d\sqrt{T})$ under the expert-guided linear reduction, and characterizing how follower expertise reshapes the leader's effective sample complexity. We instantiate it with $K$ parallel omniscient-follower estimators that share the leader's action history but maintain follower-specific reward models.
\item \textbf{Luo \& Bayati.}~\cite{Luo-Bayati-ICLR2025} introduce a geometry-aware linear bandit that exploits the spectral structure of the regularized least-squares confidence ellipsoid, balancing empirical performance against tight theoretical guarantees by adapting exploration to the eigenstructure of the design covariance and offering a portable proof technique for confidence-radius control. We apply it to the leader's own ridge-regression problem on the stacked follower features, using their $V$-norm to $V^{-1}$-norm reduction to tighten the leader's per-round confidence radius without altering the underlying feature map.
\item \textbf{GISA}~\cite{GISA} provides the frozen spherical flow
$M_\phi:\mathcal A\times\mathcal B\to\mathbb S^{n-1}$ used by all
projector features. Its native setting has one follower. The adaptation used
here averages the $K$ spherical response features before applying its learner,
whereas \name applies an SVD and retains the top-$k$ subspace. This is a
feature-level comparison; Theorem~\ref{thm:main-regret} depends on $d_\psi$
and does not claim that $k(n-k)$ replaces GISA's ambient dimension.

\item \textbf{Harris et al.}~\cite{Harris-NeurIPS2024} introduce the contextual Stackelberg game with side information, in which the leader observes a context $\mathbf{z}_t$ at every round and the follower's type is sampled from a context-conditional distribution; they prove a $\delta$-approximate extreme-point discretization lemma that reduces the leader's commitment problem on the type-conditional response polytope to a finite cover $\mathcal{E}_\mathbf{z}$ of barycentric-spanner extreme points, yielding $\tilde{\mathcal{O}}(\sqrt{T})$ full-feedback regret and $\tilde{\mathcal{O}}(T^{2/3})$ bandit-feedback regret. Although the bandit-feedback rate was subsequently improved to $\tilde{\mathcal{O}}(\sqrt{T})$ by \cite{Balcan-ICLR2026}, Harris et al. remain the canonical contextual-Stackelberg baseline because they originate the polytope-discretization and utility-linearization machinery that all subsequent contextual-Stackelberg learners inherit. We adapt it to the multi-player simultaneous-followers setting by stacking the $K$ heterogeneous follower responses into the context vector $\mathbf{z}_t$ and applying their $\delta$-approximate extreme-point discretization to the projected joint-response polytope, with the leader running an Exp4-style policy aggregator over the resulting finite policy class.
\item \textbf{Balcan et al.}~\cite{Balcan-ICLR2026} develop a nearly-optimal bandit learner for contextual Stackelberg games with side information, reducing the leader's commitment problem to a $K$-dimensional linear contextual bandit through a polytope discretization argument grounded in $\delta$-approximate extreme points, and closing the bandit-feedback regret gap left open by \cite{Harris-NeurIPS2024}. We adapt it to the multi-player simultaneous-followers setting by replacing the type-conditional context with the stacked best-response vector and inheriting their barycentric-spanner exploration schedule.
\end{itemize}

\subsection{Implementation Details}\label{app-sec:implementation details}
The experimental environment uses Intel(R) Xeon(R) Platinum 8462Y+ CPU and NVIDIA A800 GPU with 80~GB memory, with eight physical CPU cores and 128~GB of system memory allocated per GPU. The software stack is built on Python 3.11 and PyTorch 2.6.0 with CUDA 11.8; we additionally rely on NumPy 1.26, SciPy 1.13, and scikit-learn 1.5 for the linear-algebra primitives that underlie the per-action SVD of the stacked response matrix $M_K(a)\in\mathbb{R}^{K\times n}$. The bipartite normalizing flow $M_\phi$ inherited from \cite{GISA} is loaded from an offline-trained checkpoint, 
this guarantees that \name and the GISA baseline observe identical embedded-response data and that any performance gap is attributable solely to the Grassmann projection step. All baselines hyperparameters are tuned on a held-out validation seed and frozen across five evaluation seeds. Furthermore, for the sake of statistical fairness, each run 1000 independent simulations, and gives the \name simulating time estimate: 800 epochs at approximately 16 seconds per epoch, about 3.6 GPU-hours per run.

For optimization we use the AdamW optimizer with an initial learning rate of $1\times 10^{-3}$ and a weight decay of $0.05$ when training the auxiliary neural components of NeuralUCB \cite{NeuralUCB} and Grinder \cite{Grinder}, while the closed-form ridge updates of \name, Luo and Bayati \cite{Luo-Bayati-ICLR2025}, GISA \cite{GISA}, and Balcan et al \cite{Balcan-ICLR2026} are computed exactly via Sherman-Morrison rank-one updates. The learning rate follows a cosine annealing schedule with a $5$-round warm-up phase. For the closed-form learners we set the ridge regularizer $\lambda=1.0$, matching the specification of Theorem~\ref{thm:main-regret}, and tune the confidence multiplier on a held-out validation seed. For the neural baselines we use a two-layer fully-connected network with hidden width $128$ and ReLU activation, in line with the recommended configuration of \cite{NeuralUCB}.

For the multi-player Newsvendor Pricing Game (NPG) we follow the simulator of \cite{cesabianchi2024newsvendor}, with $K=3$ heterogeneous retailers whose cost coefficients, demand sensitivities, and risk aversions are sampled from disjoint type clusters to ensure response heterogeneity; the leader's action set $\mathcal{A}$ is discretized on a uniform price grid of cardinality $|\mathcal{A}|=64$. For the multi-player one-dimensional Stackelberg game we follow the construction of \cite{GISA}, scaling it to $K=3$ followers with idiosyncratic best-response Lipschitz constants drawn from $[0.5, 2.0]$. For both environments the reported horizon is $T=200$, consistent with $R(T)/T$ in Table~\ref{tab:model_comparison}; the ambient embedding dimension is $n=8$, with $k=1$ for NPG and $k=2$ for $\mathbb R^1$. The sub-Gaussian noise proxy is $\sigma=0.1$, and the specified parameter bound is $S=1.0$.

\section{More Experimental Results}\label{app-sec:more-exp-result}

\subsection{Rank Diagnostic of the Stacked Response Matrix}\label{app-sec:rank-diagnostic}
The provided artifact contains no numerical singular-value spectra,
$\varepsilon$-rank summaries, empirical estimates of $d_\psi$, or sensitivity
results over $k$.

\tbl{tab:grassmann-differences-appendix} records a representational
distinction: \name uses vectorized projectors. 
\begin{table*}[ht]
    \centering
    \huge
    \resizebox{\textwidth}{!}{%
    \begin{tabular}{l|cccccc}
    \toprule
     & Balcan et al.~\cite{Balcan-ICLR2026} & GISA~\cite{GISA} & Luo \& Bayati~\cite{Luo-Bayati-ICLR2025} & Harris et al.~\cite{Harris-NeurIPS2024} & Zhao et al.~\cite{Zhao-ICML2023} & \textbf{\name~(Ours)} \\
    \midrule
    Feature & $\mathbf{u}(\mathbf{z},\mathbf{x})\!\in\!\mathbb{R}^{K}$ & $\phi(a,b)\!\in\!\mathbb{S}^{D-1}$ & $x_s\!\in\!\mathbb{R}^{d}$ & $\mathbf{1}_{\sigma^{(\mathbf{x})}}\!\in\!\{0,1\}^{K}$ & $\phi(a,b)\!\in\!\mathbb{R}^{d}$ & $\psi(a){=}\mathrm{vec}(P(a))\!\in\!\mathbb{R}^{n^{2}}$ \\
    Geometry & $\Delta^{K}$ & $\mathbb{S}^{D-1}$ & $\mathbb{R}^{d}$ & $\mathcal{E}_{\mathbf{z}}\!\subset\!\Delta^{K}$ & $\mathcal{H}\!\subset\!C(\mathcal{A}{\times}\mathcal{B})$ & $\mathrm{Gr}(k,n)$ \\
    Complexity quantity & $K$ & $D$ & $d$ & $K$ & $N(\epsilon,\mathcal{H})$ & $d_\psi\le n(n+1)/2$ \\
    Reported/derived $R(T)$ & $\tilde{O}(K\sqrt{T})$ &  no closed-form report & $\tilde{O}(d\sqrt{T})$ & $\tilde{O}(T^{2/3})$ & $O\!\left(T^{\frac{d+1}{d+2}}\right)$ & $\tilde{O}(d_\psi\sqrt T)$ \\
    \bottomrule
    \end{tabular}%
    }
    \caption{Native feature spaces and reported guarantees. Rates are not directly comparable because the original methods use different game and information models. For \name, $d_\psi$ is the projector-feature span dimension and the simplified rate assumes fixed problem scales and controlled optimization error.
    }
    \label{tab:grassmann-differences-appendix}
\end{table*}

\subsection{Response Query Oracle: Instantiations and Application Domains}\label{app-sec:oracle-details}
The response query oracle $\mathsf{O}_{\mathrm{br}}$ is an additional
information source rather than a consequence of bandit feedback.
\emph{(i) Analytic evaluation.} If the full follower utility, including the
type needed to evaluate it, is available, strict concavity makes $b_j(a)$ the
unique solution of a concave optimization problem.
\emph{(ii) Follower-side simulator.} A game engine or environment model that returns the follower's best response numerically at any queried $a$; this is the natural instantiation whenever an interactive simulator is available.
\emph{(iii) Offline-trained response model.} A learned model is admissible for
the present theorem only when treated as the exact oracle defining the studied
environment. Approximation error relative to real followers would induce
feature and reward misspecification and is outside
Theorem~\ref{thm:main-regret}.
Crucially, reward observation and oracle access are independent: the leader still observes only the noisy scalar reward $r_t$ of \eqref{eq:reward} after committing to $a_t$, whereas $\mathsf{O}_{\mathrm{br}}$ is invoked purely at feature-construction time to evaluate candidate best responses without revealing the realized reward. \sect{sec:method} then instantiates this oracle to construct the projector feature $\psi(a)$.

\noindent\textbf{Comparison to contextual Stackelberg feedback.} The oracle is
strictly stronger than the bandit-feedback models of
\citet{Harris-NeurIPS2024} and \citet{Balcan-ICLR2026}: with $m$ candidates,
the learner obtains $mK$ off-policy responses before one committed reward
observation. 

\subsection{Extensions and Limitations}\label{app-sec:extensions-limitations}
The guarantee assumes exact off-policy best-response queries, a uniform
top-$k$ singular-value gap, exact projector-feature realizability, stationary
followers, and controlled UCB optimization error. It does not cover approximate
response models, near-tied singular subspaces, rewards that depend on discarded
singular values or follower identity, or a continuous-action heuristic with
unbounded $\sum_t\eta_t$. 

\subsection{Analysis of Results with Multiple Heterogeneous Followers}\label{app-sec:multi-followers}
\begin{figure}[t]
    \centering
    \includegraphics[width=\linewidth]{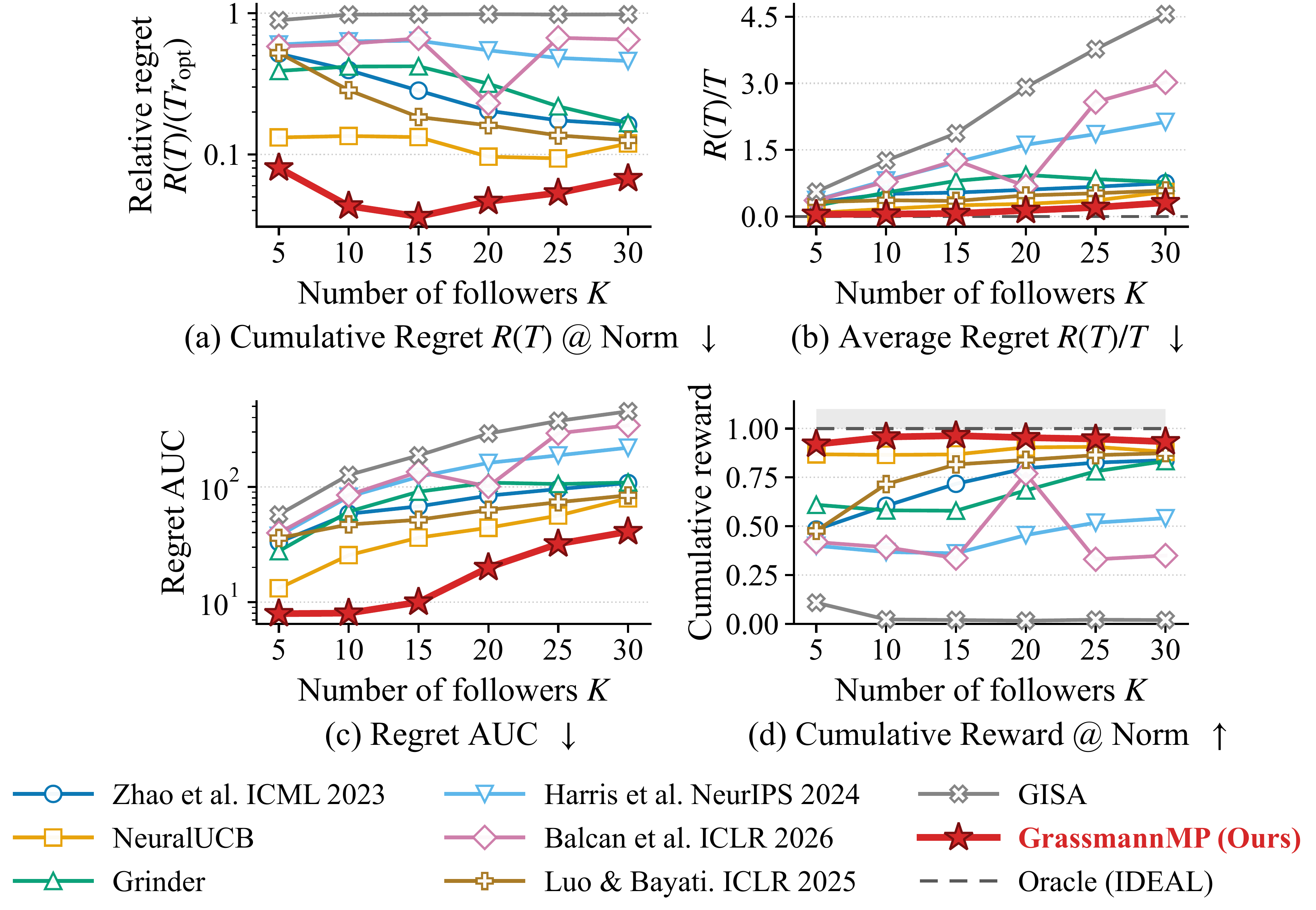}
    \caption{NPG point estimates for $K\in\{5,10,15,20,25,30\}$.}
    \label{fig:differ-k-npg-res-app}
\end{figure}

Figure~\ref{fig:differ-k-npg-res-app} shows point estimates as the number of
followers varies over $K\in\{5,10,15,20,25,30\}$ in the multi-player NPG.
Here $r_{\mathrm{opt}}$ is the optimal one-round aggregate leader reward.
Panels report relative cumulative regret $R(T)/(Tr_{\mathrm{opt}})$, average
regret $R(T)/T$, the $\sum_tR(t)$, and cumulative reward divided by
$Tr_{\mathrm{opt}}$. In the displayed runs, \name has the lowest plotted

\subsection{Results Regarding Varying Numbers of Heterogeneous Followers}\label{app-sec:exp-vary-number-follower}
\begin{figure}[htbp]  %
  \centering
  \begin{subfigure}[b]{0.49\textwidth} %
    \centering
    \includegraphics[width=\textwidth, keepaspectratio]{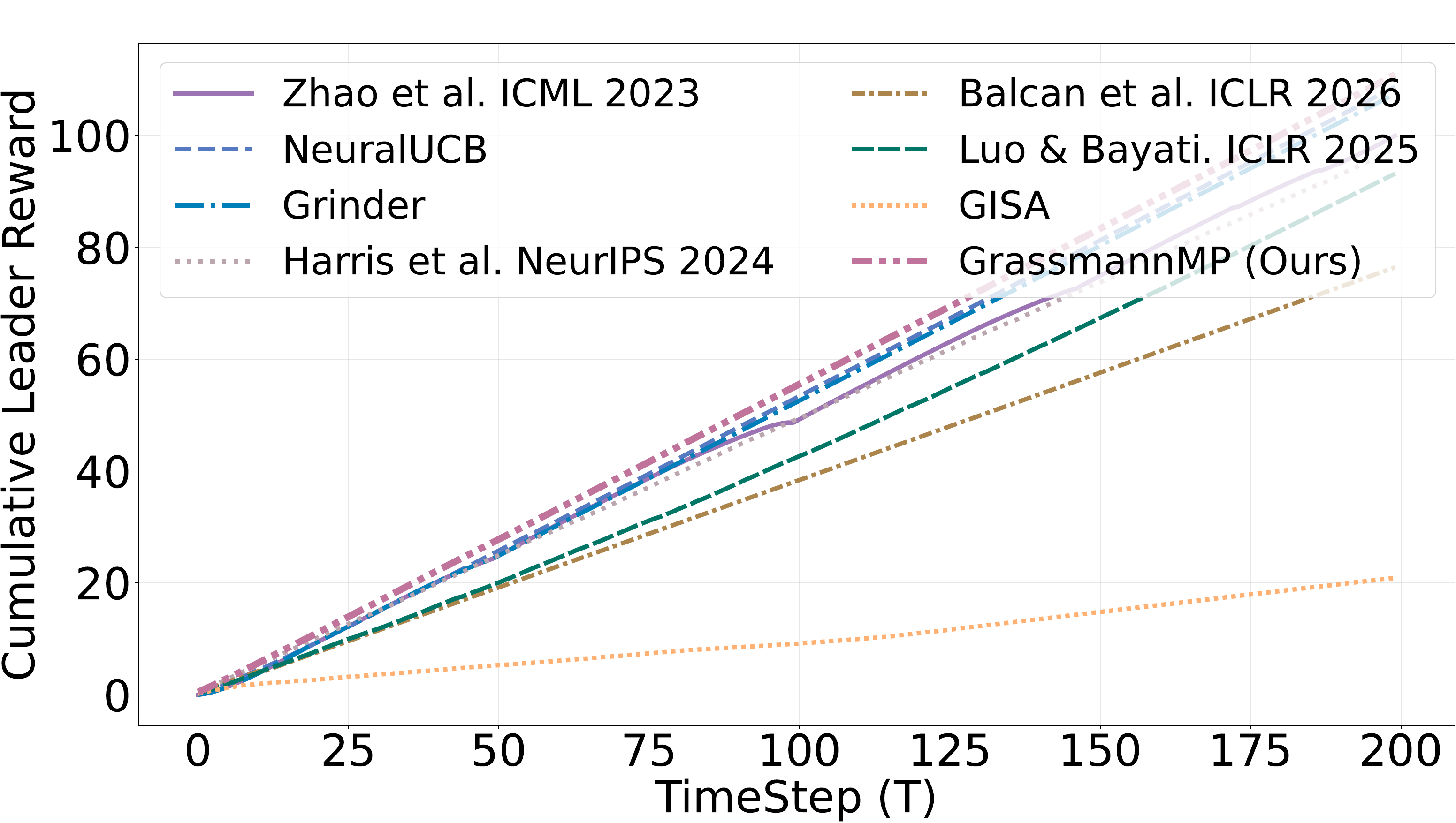} %
    \caption{Multi-player NPG: Average Cumulative Reward.} %
    \label{fig:npg-reward} %
  \end{subfigure}
  \hfill %
  \begin{subfigure}[b]{0.49\textwidth}
    \centering
    \includegraphics[width=\textwidth, keepaspectratio]{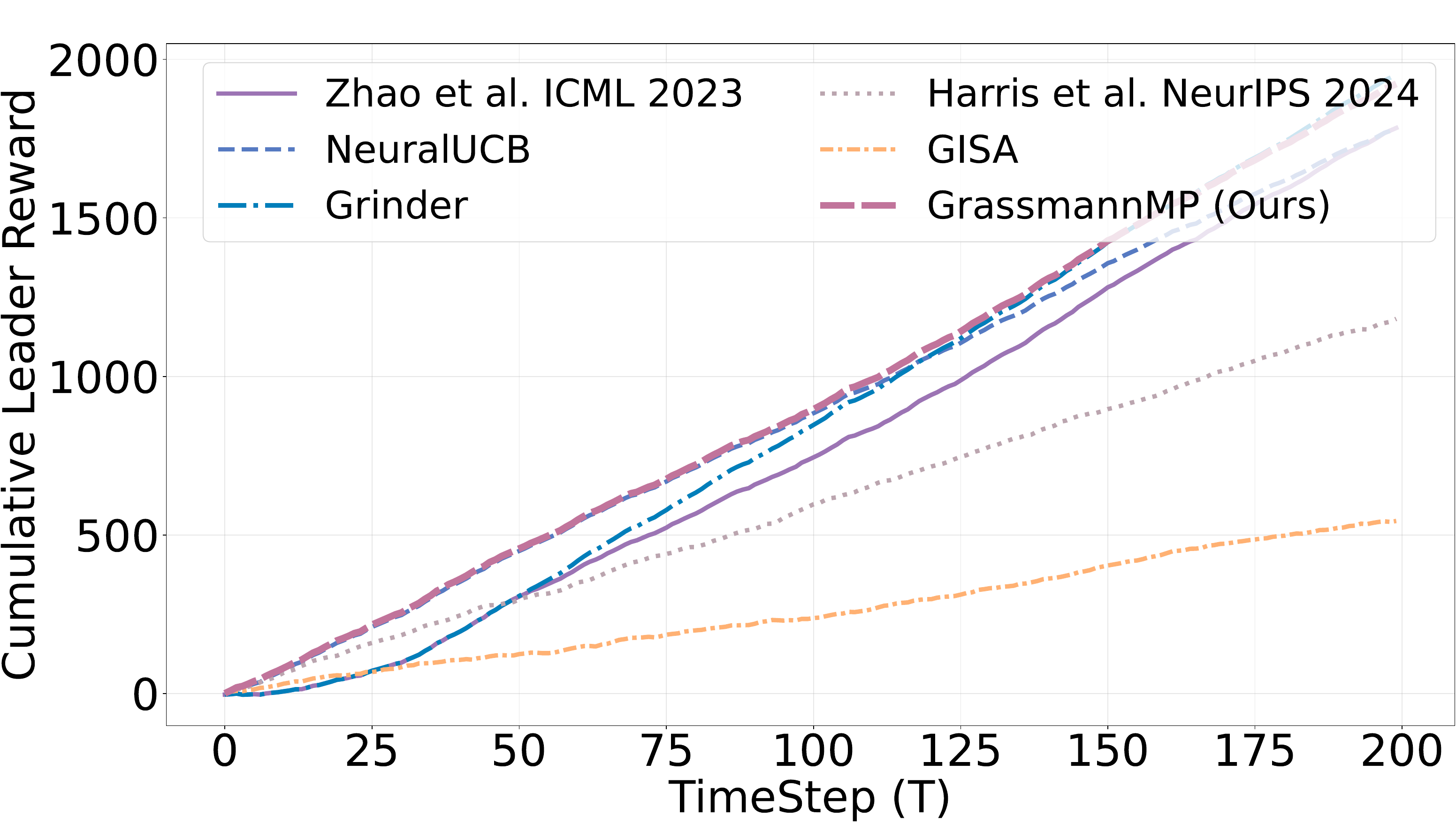}
    \caption{Multi-player $\mathbb{R}^1$: Average Cumulative Reward.}
    \label{fig:r1-reward}
  \end{subfigure}
  \caption{Cumulative-reward point estimates on multi-player NPG and $\mathbb{R}^1$ Stackelberg.} %
  \label{fig:reward-npg&stack1} %
\end{figure}

\begin{figure}[htbp]  %
  \centering
  \begin{subfigure}[b]{0.49\textwidth} %
    \centering
    \includegraphics[width=\textwidth, keepaspectratio]{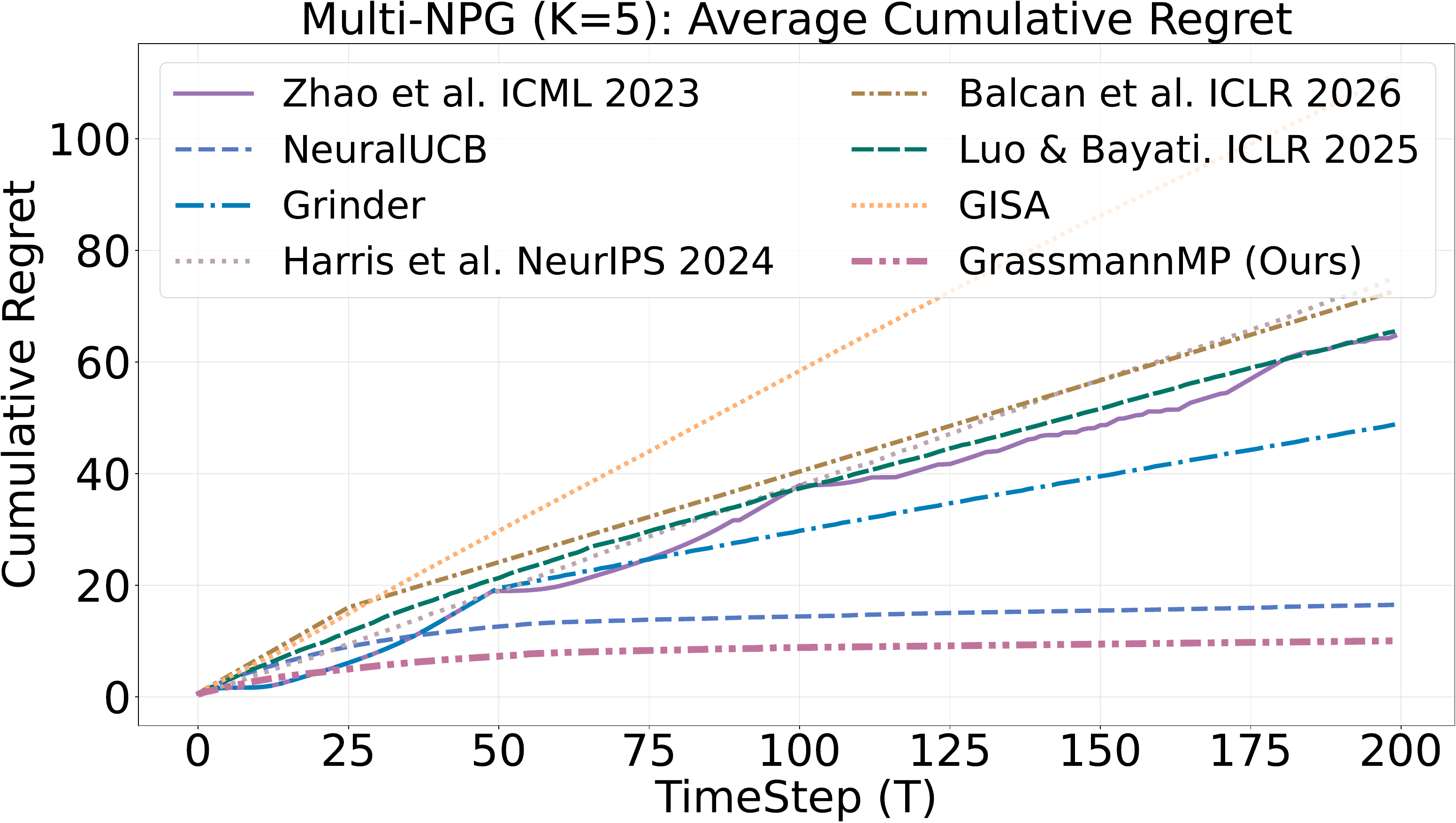} %
    \caption{Multi-player NPG: Average Cumulative Regret.} %
    \label{fig:npg-regret-k5} %
  \end{subfigure}
  \hfill %
  \begin{subfigure}[b]{0.49\textwidth}
    \centering
    \includegraphics[width=\textwidth, keepaspectratio]{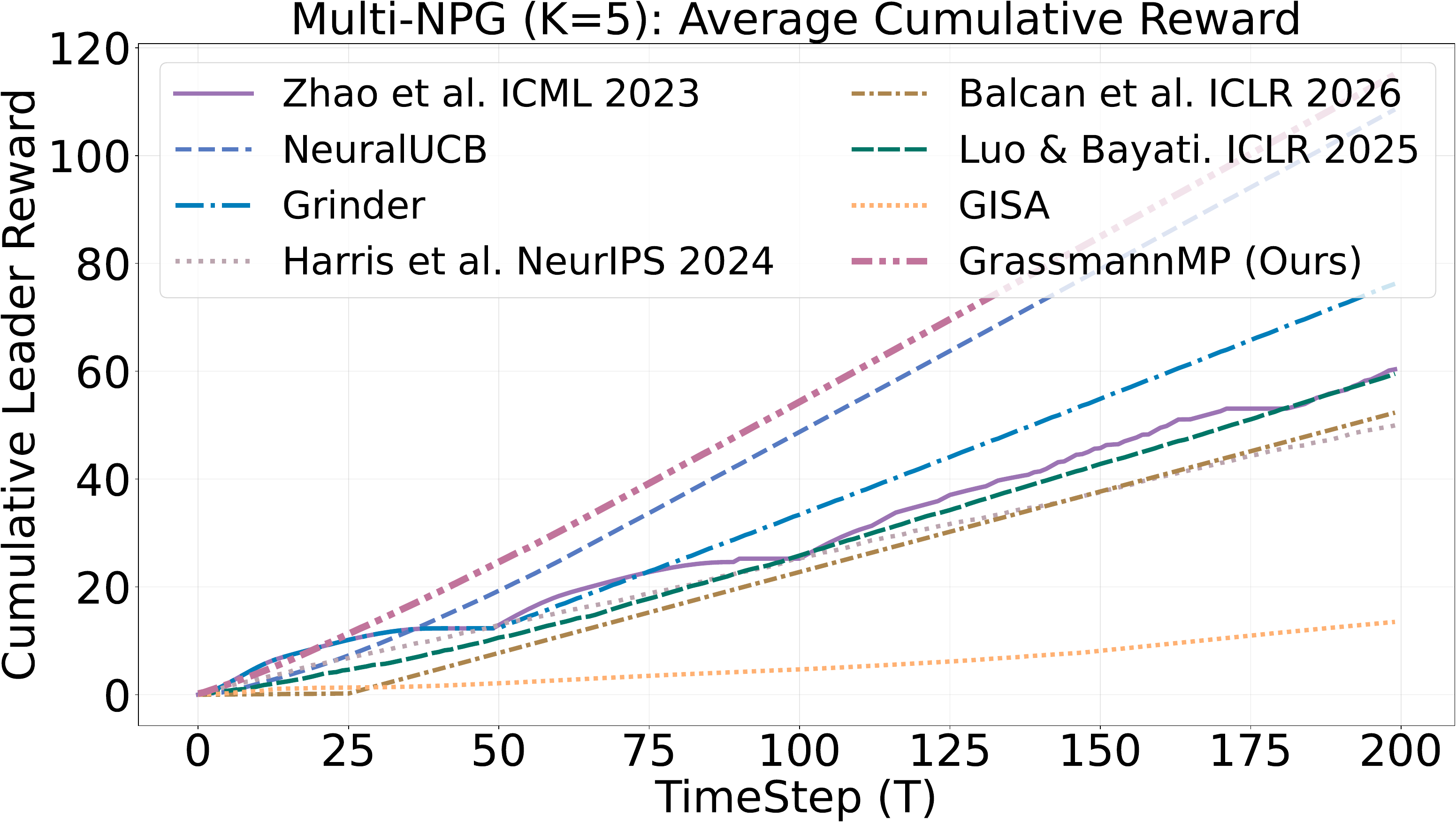}
    \caption{Multi-player NPG: Average Cumulative Reward.}
    \label{fig:r1-reward-k5}
  \end{subfigure}
  \caption{Simulation results on Multi-player NPG, 5 Heterogeneous followers.} %
  \label{fig:reward-npg-k5} %
\end{figure}
\begin{figure}[htbp]  %
  \centering
  \begin{subfigure}[b]{0.49\textwidth} %
    \centering
    \includegraphics[width=\textwidth, keepaspectratio]{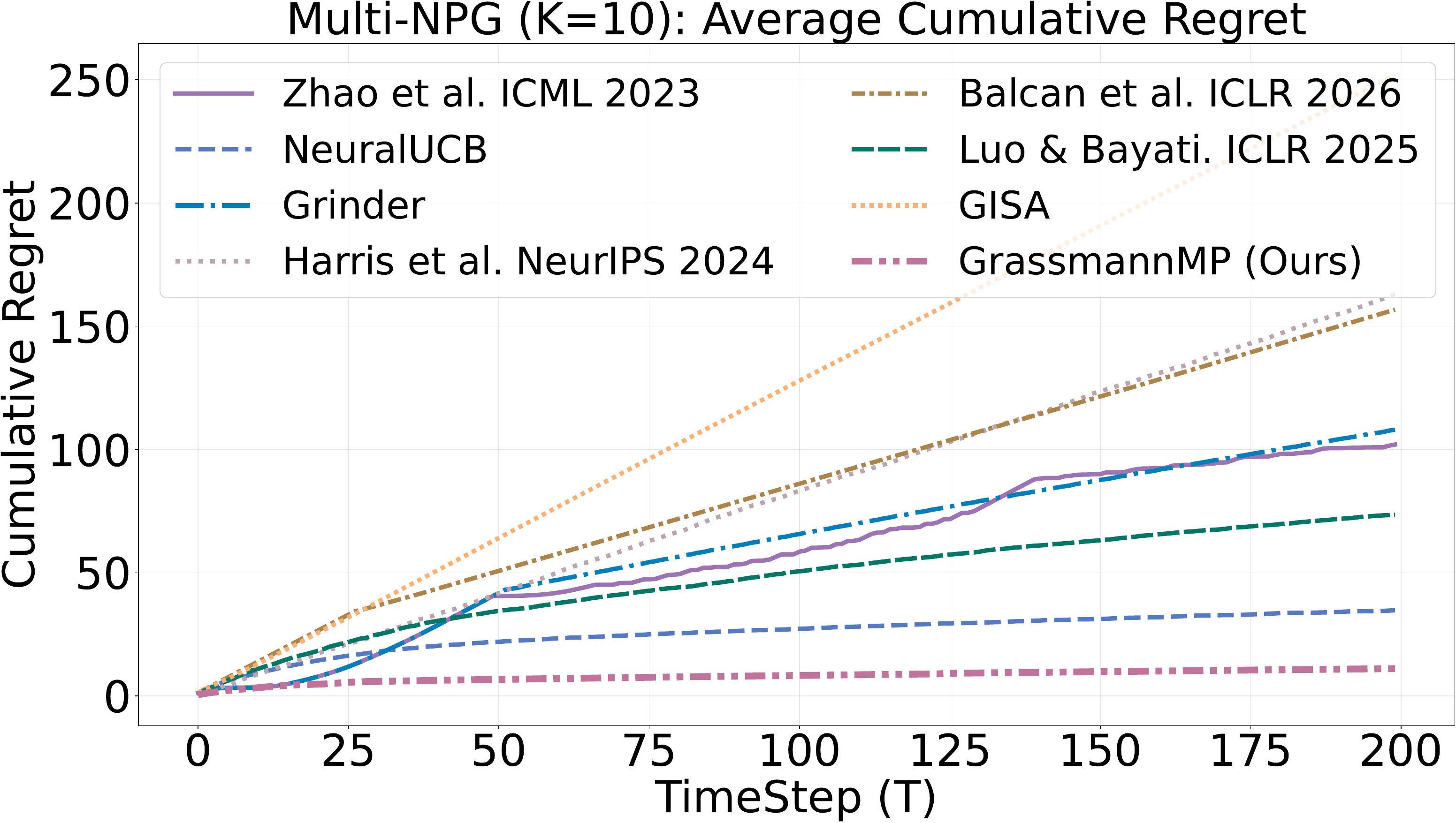} %
    \caption{Multi-player NPG: Average Cumulative Regret.} %
    \label{fig:npg-regret-k10} %
  \end{subfigure}
  \hfill %
  \begin{subfigure}[b]{0.49\textwidth}
    \centering
    \includegraphics[width=\textwidth, keepaspectratio]{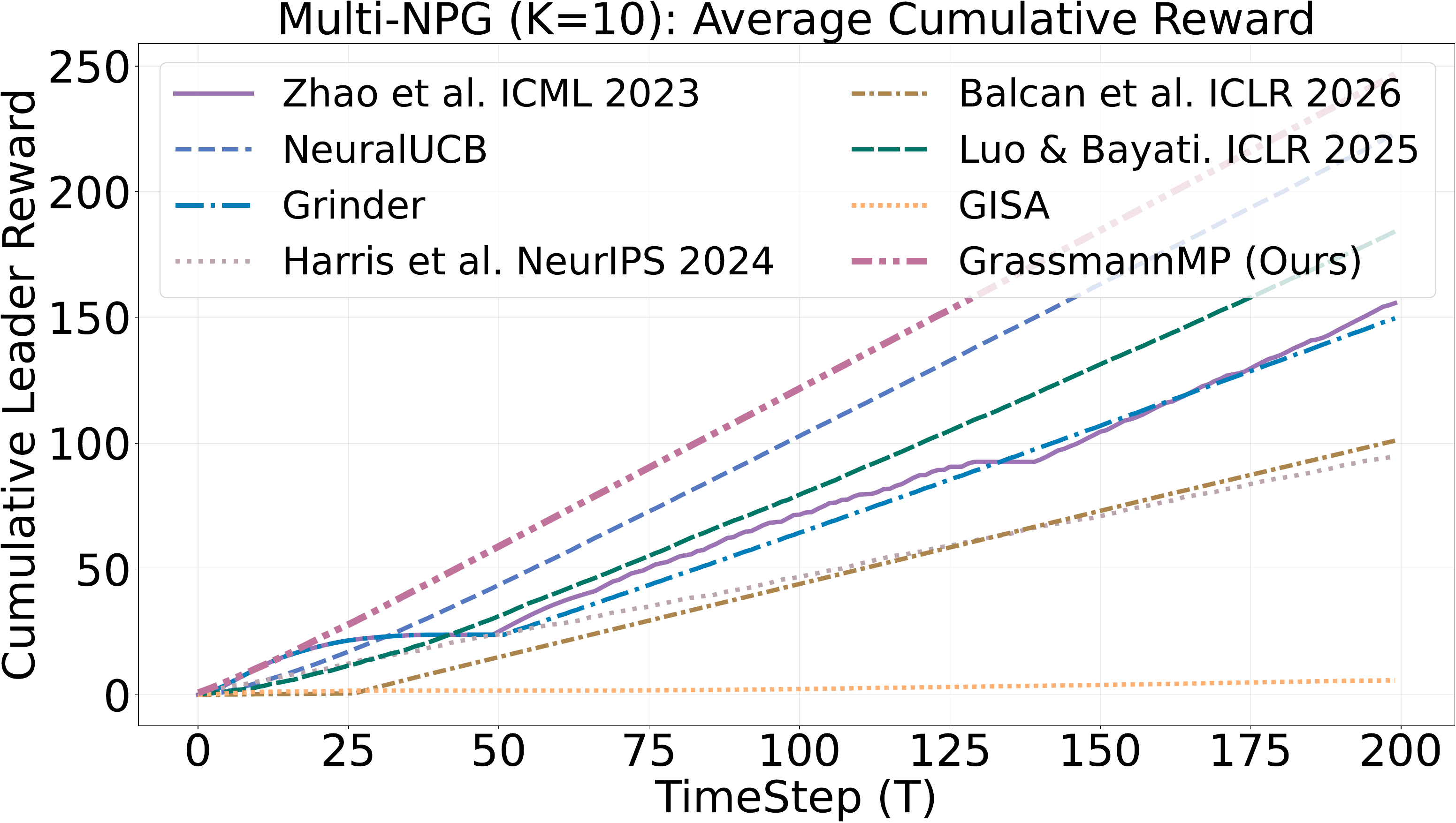}
    \caption{Multi-player NPG: Average Cumulative Reward.}
    \label{fig:r1-reward-k10}
  \end{subfigure}
  \caption{Simulation results on Multi-player NPG, 10 Heterogeneous followers.} %
  \label{fig:reward-npg-k10} %
\end{figure}
\begin{figure}[htbp]  %
  \centering
  \begin{subfigure}[b]{0.49\textwidth} %
    \centering
    \includegraphics[width=\textwidth, keepaspectratio]{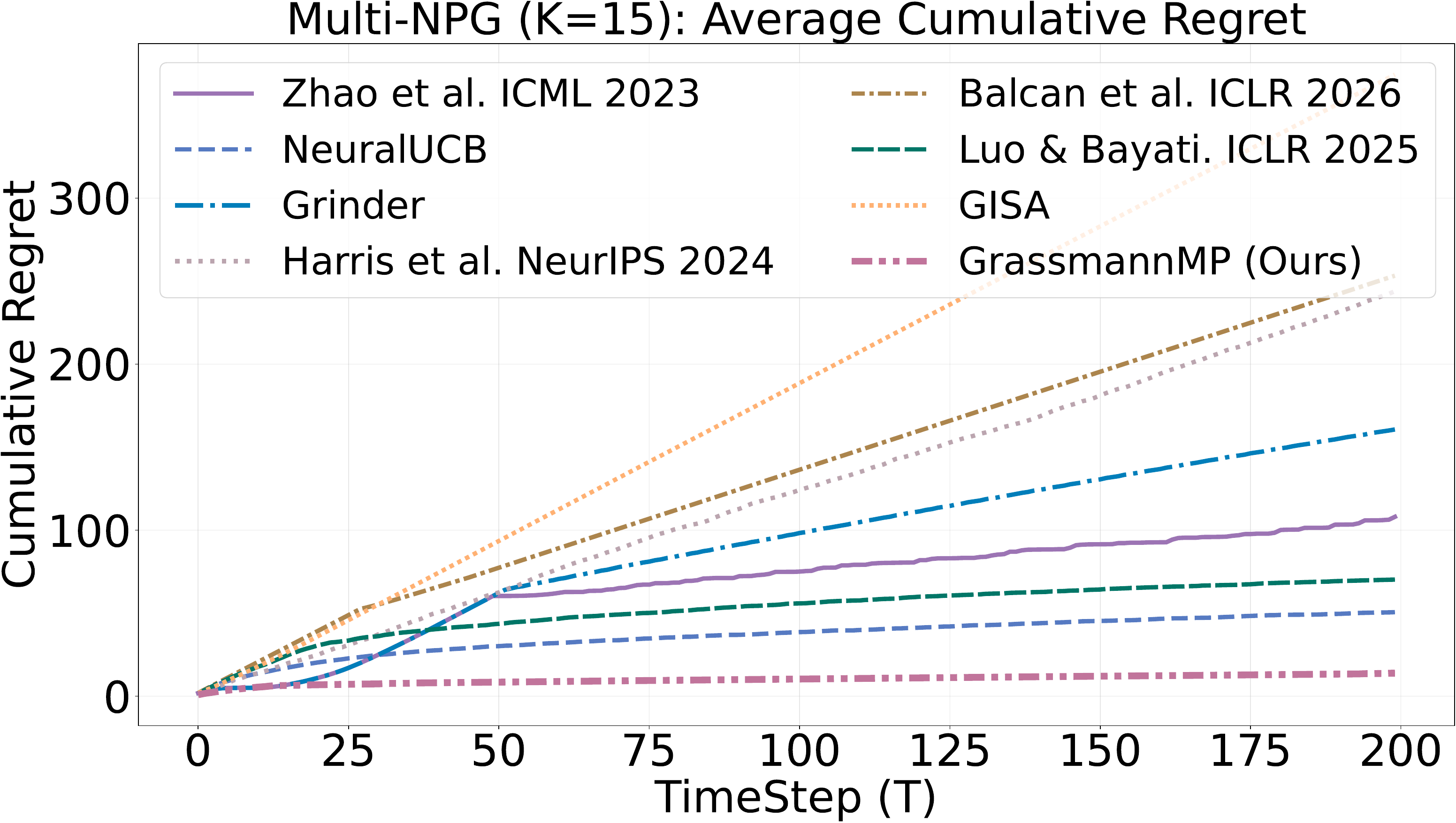} %
    \caption{Multi-player NPG: Average Cumulative Regret.} %
    \label{fig:npg-regret-k15} %
  \end{subfigure}
  \hfill %
  \begin{subfigure}[b]{0.49\textwidth}
    \centering
    \includegraphics[width=\textwidth, keepaspectratio]{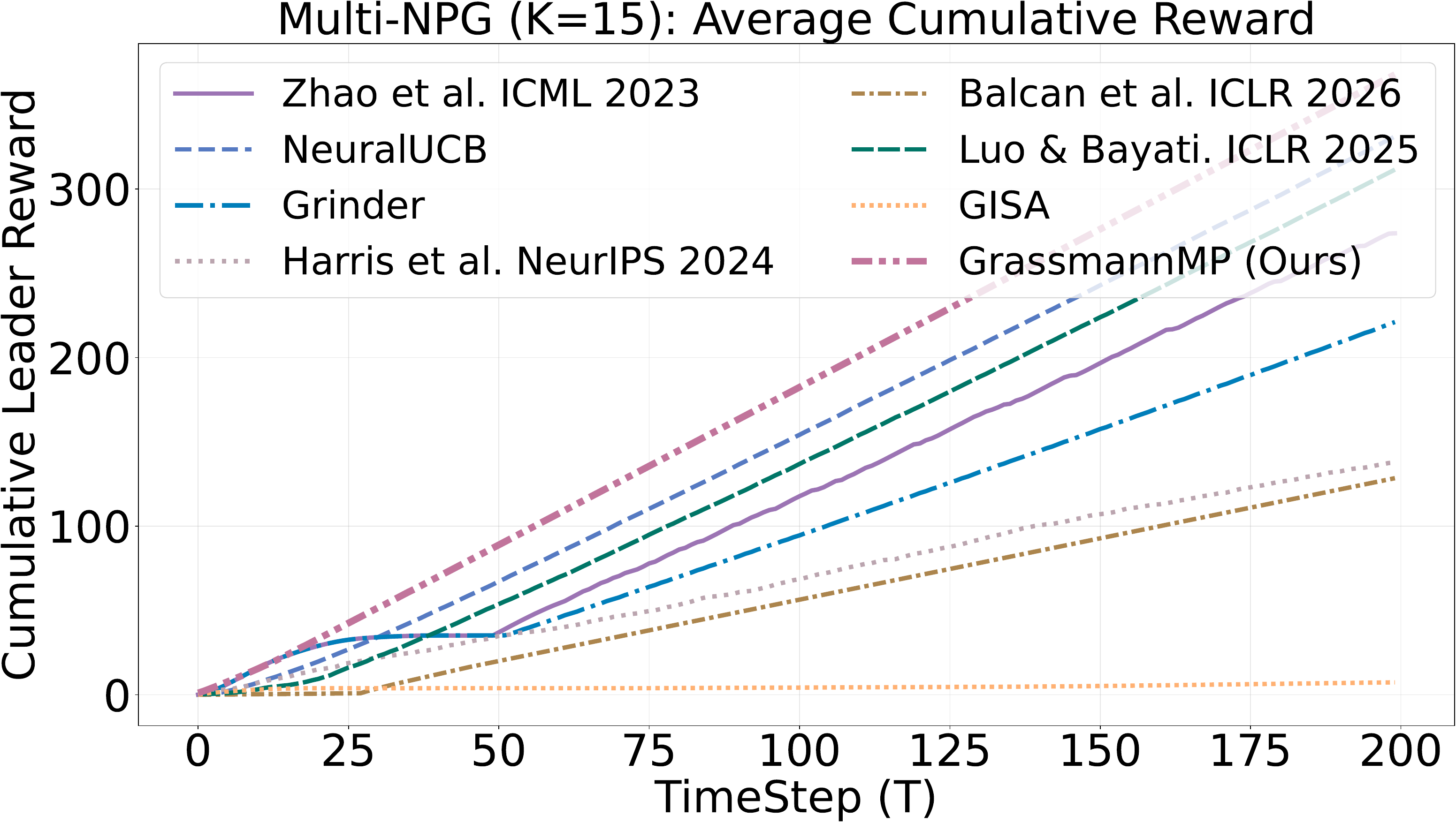}
    \caption{Multi-player NPG: Average Cumulative Reward.}
    \label{fig:r1-reward-k15}
  \end{subfigure}
  \caption{Simulation results on Multi-player NPG, 15 Heterogeneous followers.} %
  \label{fig:reward-npg-k15} %
\end{figure}
\begin{figure}[htbp]  %
  \centering
  \begin{subfigure}[b]{0.49\textwidth} %
    \centering
    \includegraphics[width=\textwidth, keepaspectratio]{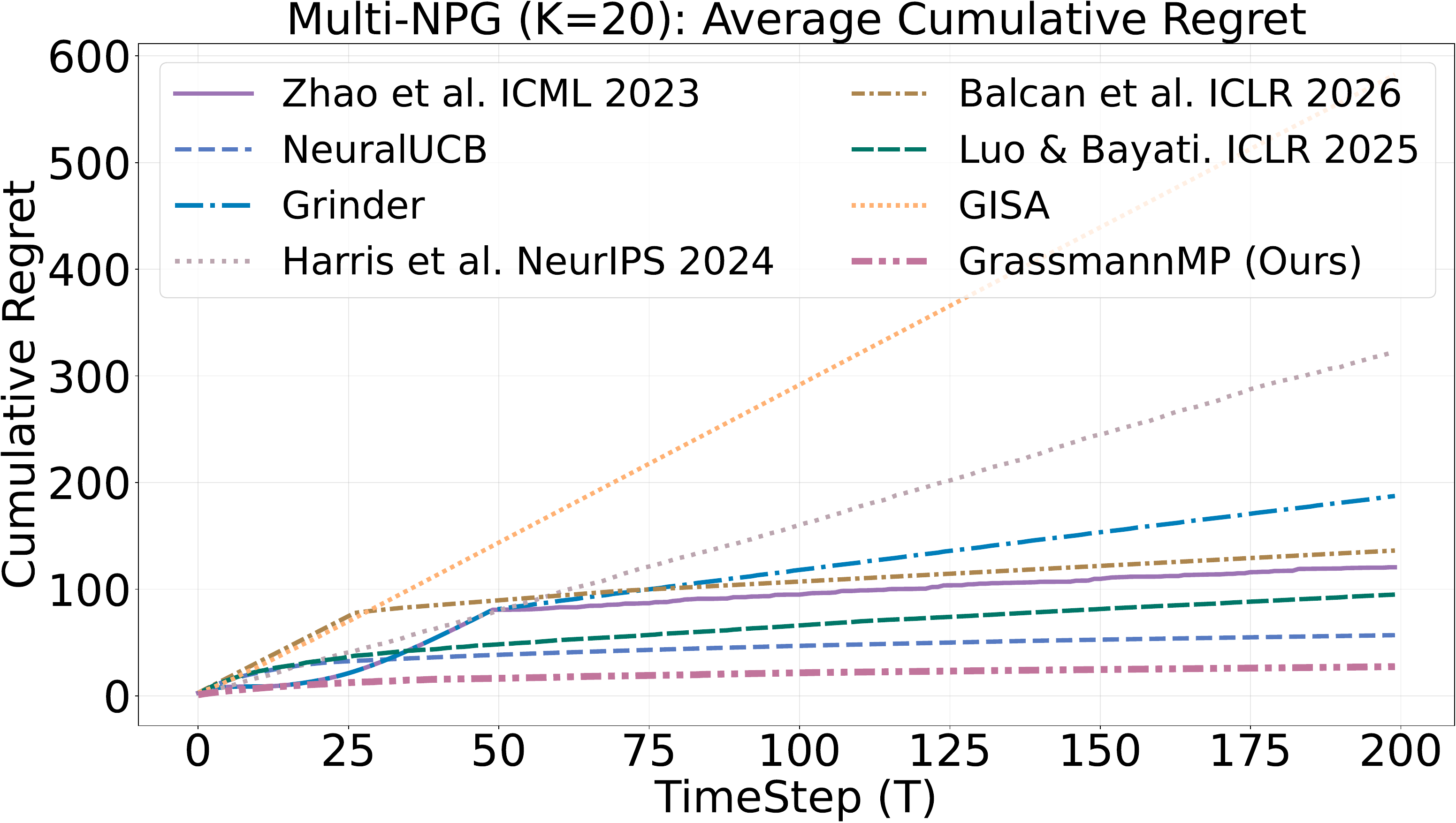} %
    \caption{Multi-player NPG: Average Cumulative Regret.} %
    \label{fig:npg-regret-k20} %
  \end{subfigure}
  \hfill %
  \begin{subfigure}[b]{0.49\textwidth}
    \centering
    \includegraphics[width=\textwidth, keepaspectratio]{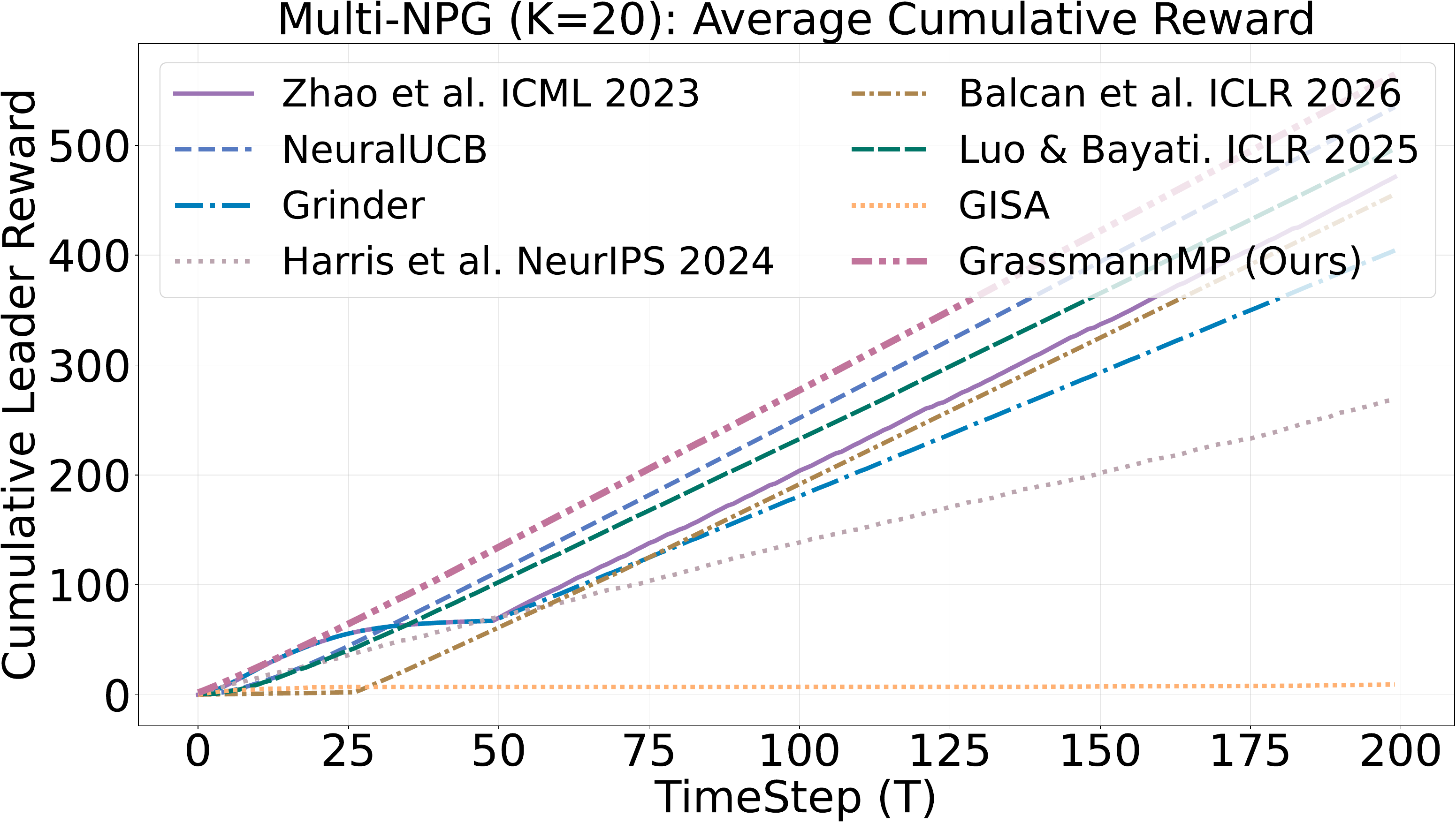}
    \caption{Multi-player NPG: Average Cumulative Reward.}
    \label{fig:r1-reward-k20}
  \end{subfigure}
  \caption{Simulation results on Multi-player NPG, 20 Heterogeneous followers.} %
  \label{fig:reward-npg-k20} %
\end{figure}
\begin{figure}[htbp]  %
  \centering
  \begin{subfigure}[b]{0.49\textwidth} %
    \centering
    \includegraphics[width=\textwidth, keepaspectratio]{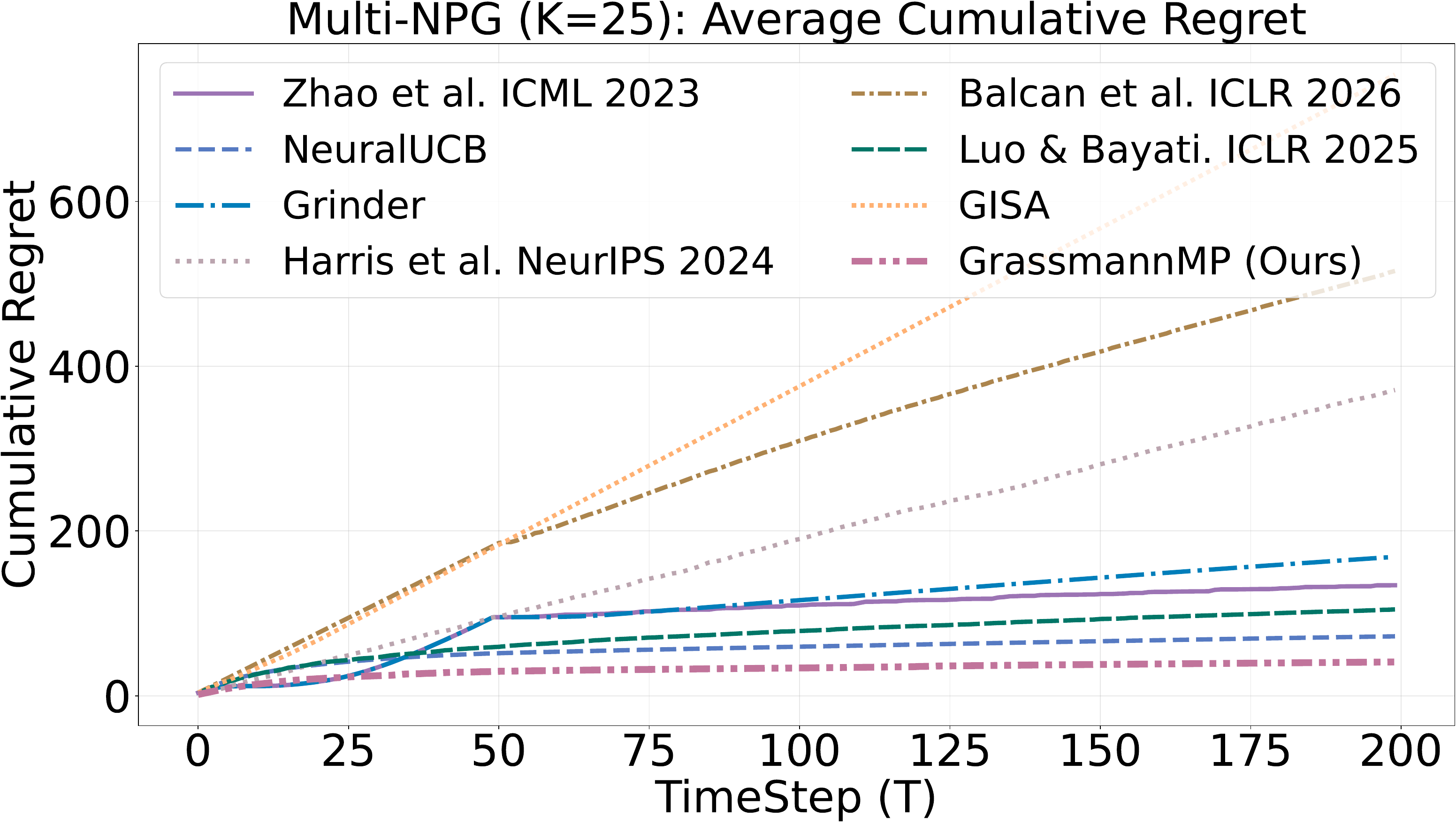} %
    \caption{Multi-player NPG: Average Cumulative Regret.} %
    \label{fig:npg-regret-k25} %
  \end{subfigure}
  \hfill %
  \begin{subfigure}[b]{0.49\textwidth}
    \centering
    \includegraphics[width=\textwidth, keepaspectratio]{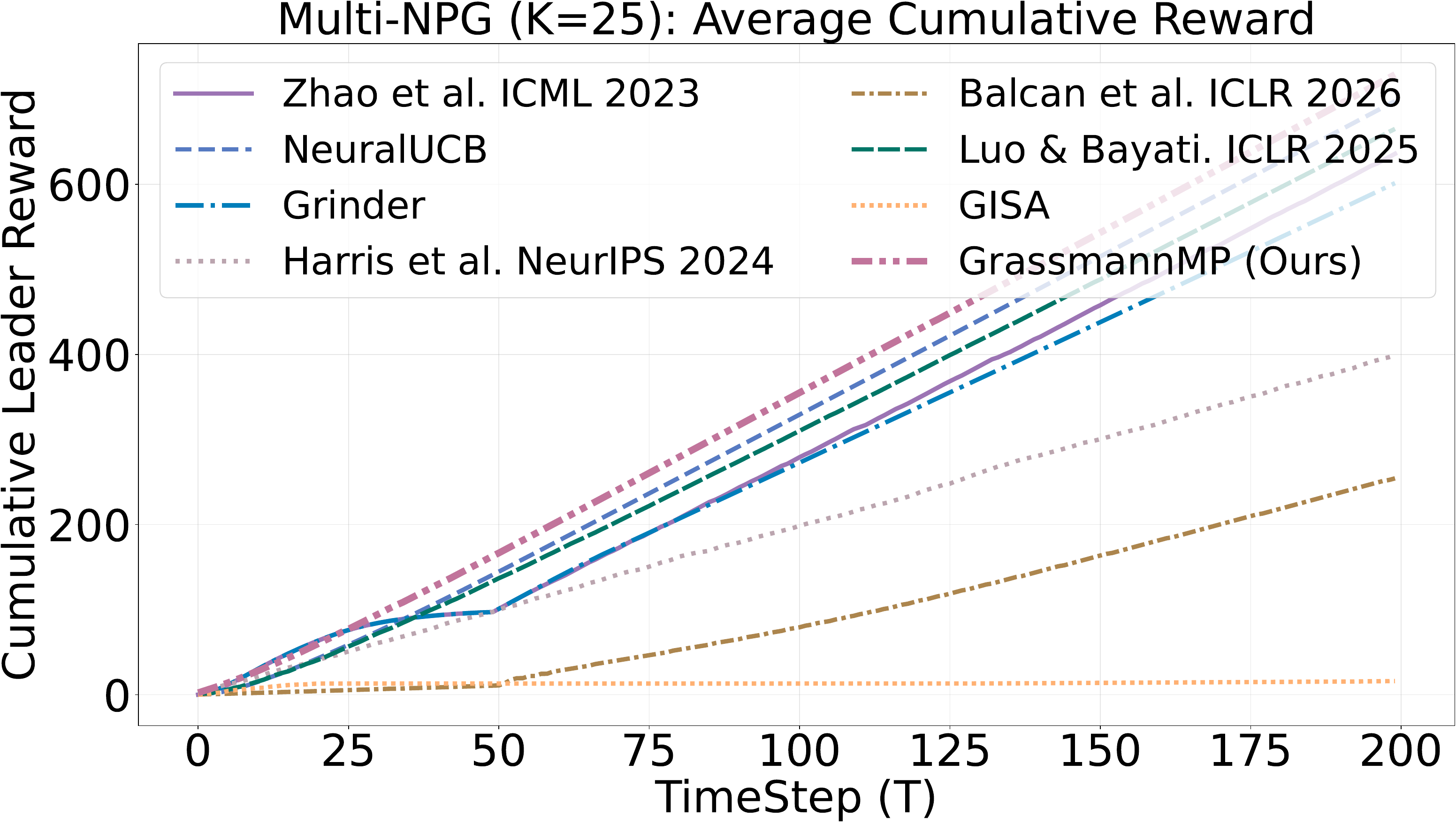}
    \caption{Multi-player NPG: Average Cumulative Reward.}
    \label{fig:r1-reward-k25}
  \end{subfigure}
  \caption{Simulation results on Multi-player NPG, 25 Heterogeneous followers.} %
  \label{fig:reward-npg-k25} %
\end{figure}
\begin{figure}[htbp]  %
  \centering
  \begin{subfigure}[b]{0.49\textwidth} %
    \centering
    \includegraphics[width=\textwidth, keepaspectratio]{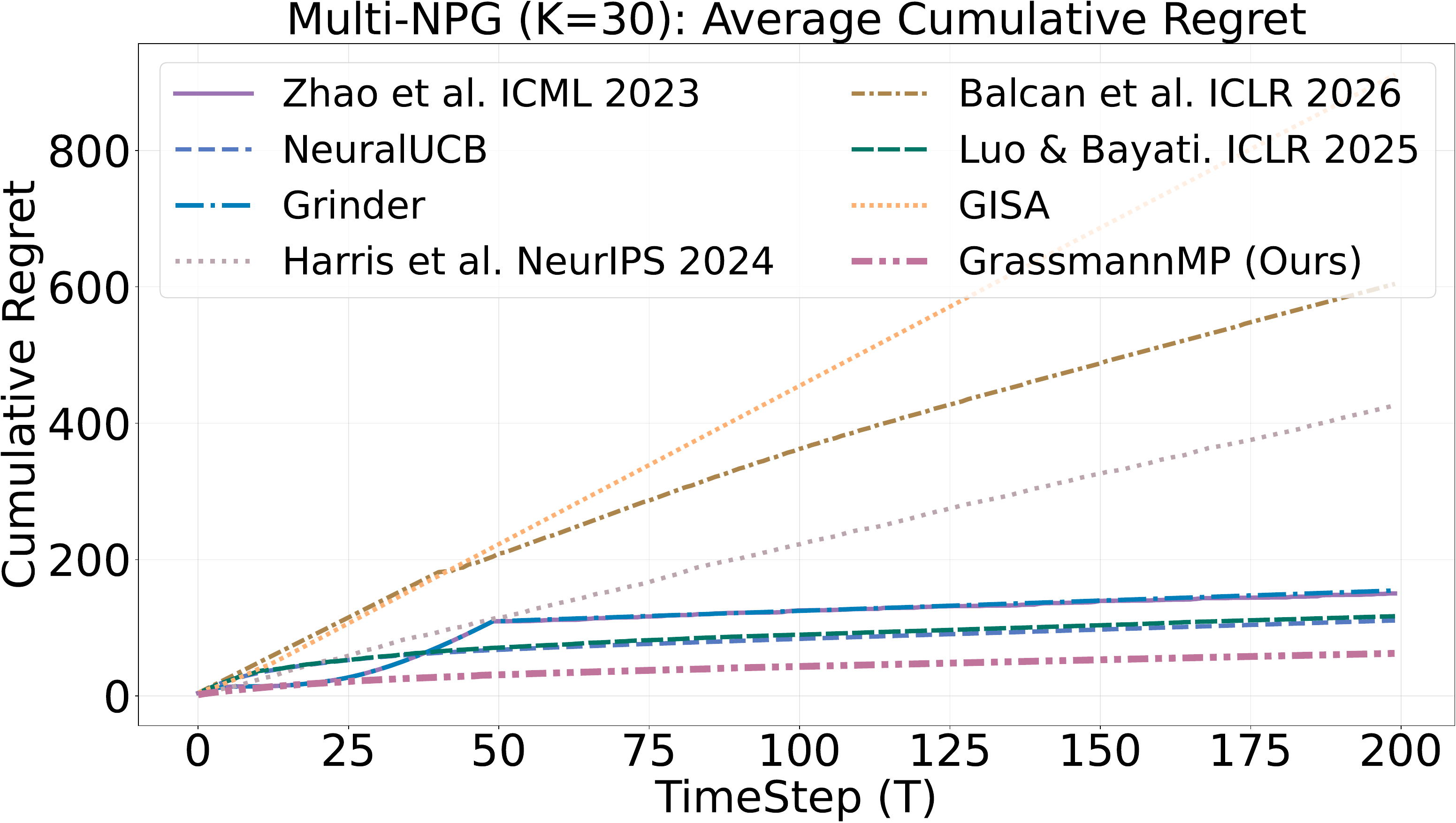} %
    \caption{Multi-player NPG: Average Cumulative Regret.} %
    \label{fig:npg-regret-k30} %
  \end{subfigure}
  \hfill %
  \begin{subfigure}[b]{0.49\textwidth}
    \centering
    \includegraphics[width=\textwidth, keepaspectratio]{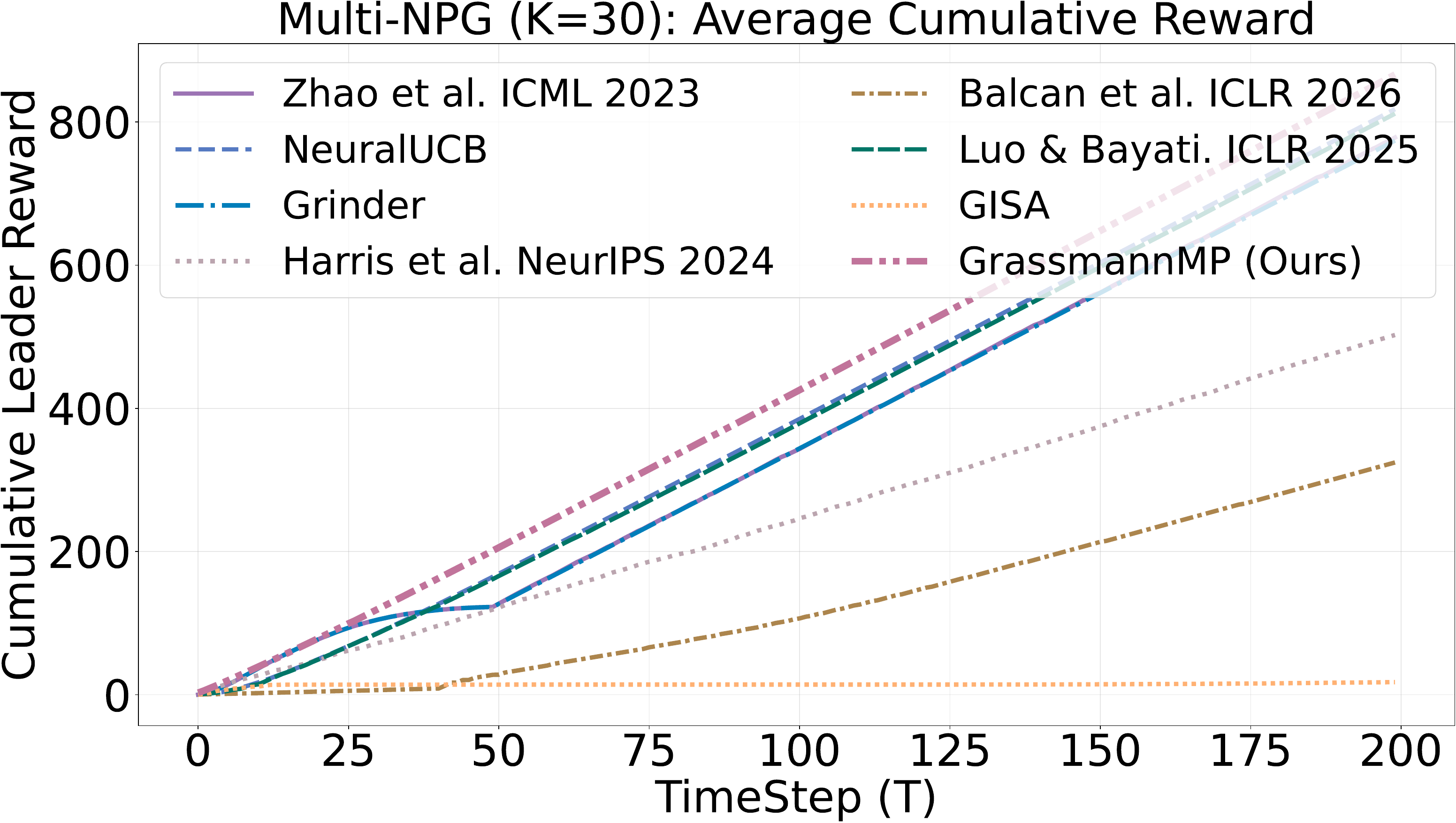}
    \caption{Multi-player NPG: Average Cumulative Reward.}
    \label{fig:r1-reward-k30}
  \end{subfigure}
  \caption{Simulation results on Multi-player NPG, 30 Heterogeneous followers.} %
  \label{fig:reward-npg-k30} %
\end{figure}

\subsection{Experimental Parameter Configuration}\label{app-sec:exp-para-conf}
\begin{figure}[htbp]
\centering
\begin{tcolorbox}[colback=black!5!white, colframe=black!75!white,
  title=Experimental Hyperparameter Configuration,
  boxrule=0.5mm, width=\textwidth, arc=2mm, auto outer arc=true]
  \scriptsize
\begin{verbatim}
SEED = 31

NUM_EPOCHS = 800
BATCH_SIZE = 2048

EARLY_STOPPING_PATIENCE = 100
EARLY_STOPPING_MIN_DELTA = 1.0e-4

STACK_EMB_HIDDEN_DIM_1 = 1024
COMMON_DIM = 8

UCB_EXPLORE = 1e-2
UCB_DISCRETIZATION = 200
UCB_DISCRETIZATION_N = 1000


MC_DISPLAY = 1000
MC_NPG = 1000

K_FOLLOWERS = 3

MC_MULTI = 1000

GAMMA_0_LIST = np.array([1.0, 0.6, 1.4])
GAMMA_1_LIST = np.array([-1.0, -1.5, -0.5])
SIGMA_DEMAND_LIST_NPG = np.array([0.3, 0.2, 0.4])


THETA_1_S1_LIST = np.array([4.0, 3.5, 4.5])
THETA_2_S1_LIST = np.array([1.0, 1.2, 0.8])
ALPHA_1_S1_LIST = np.array([2.0, 1.5, 2.5])
ALPHA_2_S1_LIST = np.array([2.0, 1.5, 2.5])
LAMBDA_S1_LIST  = np.array([0.9, 1.0, 0.8])


THETA_A_LIST = [
    np.array([-0.59865848, -0.95071431,  0.15601864, -0.73199394,  0.37454012]),
    np.array([ 0.43147209, -0.21342147,  0.79354817, -0.13207856,  0.05014621]),
    np.array([-0.18094367,  0.82037105, -0.34518229,  0.51043297, -0.92118534]),
]
THETA_B_LIST = [
    np.array([-0.86617615,  0.70807258, -0.15599452,  0.60111501, -0.05808361]),
    np.array([-0.69294092,  0.56645806, -0.12479562,  0.48089201, -0.04646689]),
    np.array([-1.12602900,  0.92049435, -0.20279288,  0.78144951, -0.07550869]),
]

\end{verbatim}
\end{tcolorbox}
\caption{Experimental hyperparameter configuration.}
\label{app_fig:exp-para-conf}
\end{figure}
\begin{figure}[htbp]
\centering
\begin{tcolorbox}[colback=black!5!white, colframe=black!75!white,
  title=Experimental Hyperparameter Configuration 5 Followers,
  boxrule=0.5mm, width=\textwidth, arc=2mm, auto outer arc=true]
  \scriptsize
\begin{verbatim}
SEED = 31

MC_DISPLAY = 1000
MC_NPG = 1000

K_FOLLOWERS = 5

[K=5] gamma_0 = [0.508, 0.8859, 0.5825, 0.9979, 0.9487]
[K=5] gamma_1 = [-0.7729, -1.3156, -0.7763, -1.3603, -0.5086]
[K=5] sigma   = [0.2312, 0.3776, 0.3288, 0.2208, 0.371]
\end{verbatim}
\end{tcolorbox}
\caption{Experimental hyperparameter configuration, K=5.}
\label{app_fig:exp-5follow-conf}
\end{figure}
\begin{figure}[htbp]
\centering
\begin{tcolorbox}[colback=black!5!white, colframe=black!75!white,
  title=Experimental Hyperparameter Configuration 10 Followers,
  boxrule=0.5mm, width=\textwidth, arc=2mm, auto outer arc=true]
  \scriptsize
\begin{verbatim}
SEED = 31

MC_DISPLAY = 1000
MC_NPG = 1000

K_FOLLOWERS = 10

[K=10] gamma_0 = [0.508, 0.8859, 0.5825, 0.9979, 0.9487, 
                  1.2054, 0.7978, 1.1213, 1.0609, 0.5898]


[K=10] gamma_1 = [-0.7729, -1.3156, -0.7763, -1.3603, -0.5086, 
                  -1.4511, -1.1425, -0.8588, -0.8788, -1.3293]


[K=10] sigma   = [0.2312, 0.3776, 0.3288, 0.2208, 0.371, 
                  0.3137, 0.2826, 0.3637, 0.3031, 0.3498]

\end{verbatim}
\end{tcolorbox}
\caption{Experimental hyperparameter configuration, K=10.}
\label{app_fig:exp-10follow-conf}
\end{figure}
\begin{figure}[htbp]
\centering
\begin{tcolorbox}[colback=black!5!white, colframe=black!75!white,
  title=Experimental Hyperparameter Configuration 15 Followers,
  boxrule=0.5mm, width=\textwidth, arc=2mm, auto outer arc=true]
  \scriptsize
\begin{verbatim}
SEED = 31

MC_DISPLAY = 1000
MC_NPG = 1000

K_FOLLOWERS = 15

[K=15] gamma_0 = [0.508, 0.8859, 0.5825, 0.9979, 0.9487, 
                  1.2054, 0.7978, 1.1213, 1.0609, 0.5898, 
                  0.5089, 0.8823, 1.397, 0.5289, 1.4615]

[K=15] gamma_1 = [-0.7729, -1.3156, -0.7763, -1.3603, -0.5086, 
                  -1.4511, -1.1425, -0.8588, -0.8788, -1.3293, 
                  -1.4006, -1.1964, -1.2798, -0.7629, -1.1591]

[K=15] sigma   = [0.2312, 0.3776, 0.3288, 0.2208, 0.371, 
                  0.3137, 0.2826, 0.3637, 0.3031, 0.3498, 
                  0.2633, 0.2049, 0.2443, 0.335, 0.299]
\end{verbatim}
\end{tcolorbox}
\caption{Experimental hyperparameter configuration, K=15.}
\label{app_fig:exp-15follow-conf}
\end{figure}
\begin{figure}[htbp]
\centering
\begin{tcolorbox}[colback=black!5!white, colframe=black!75!white,
  title=Experimental Hyperparameter Configuration 20 Followers,
  boxrule=0.5mm, width=\textwidth, arc=2mm, auto outer arc=true]
  \scriptsize
\begin{verbatim}
SEED = 31

MC_DISPLAY = 1000
MC_NPG = 1000

K_FOLLOWERS = 20

[K=20] gamma_0 = [0.508, 0.8859, 0.5825, 0.9979, 0.9487, 
                  1.2054, 0.7978, 1.1213, 1.0609, 0.5898, 
                  0.5089, 0.8823, 1.397, 0.5289, 1.4615, 
                  1.2452, 1.2236, 0.6837, 1.0871, 1.2164]

[K=20] gamma_1 = [-0.7729, -1.3156, -0.7763, -1.3603, -0.5086, 
                  -1.4511, -1.1425, -0.8588, -0.8788, -1.3293, 
                  -1.4006, -1.1964, -1.2798, -0.7629, -1.1591,
                  -0.8165, -0.5269, -0.8079, -1.1463, -0.8059]

[K=20] sigma   = [0.2312, 0.3776, 0.3288, 0.2208, 0.371, 
                  0.3137, 0.2826, 0.3637, 0.3031, 0.3498, 
                  0.2633, 0.2049, 0.2443, 0.335, 0.299, 
                  0.3376, 0.3179, 0.3348, 0.274, 0.2518]
\end{verbatim}
\end{tcolorbox}
\caption{Experimental hyperparameter configuration, K=20.}
\label{app_fig:exp-20follow-conf}
\end{figure}
\begin{figure}[htbp]
\centering
\begin{tcolorbox}[colback=black!5!white, colframe=black!75!white,
  title=Experimental Hyperparameter Configuration 25 Followers,
  boxrule=0.5mm, width=\textwidth, arc=2mm, auto outer arc=true]
  \scriptsize
\begin{verbatim}
SEED = 31

MC_DISPLAY = 1000
MC_NPG = 1000

K_FOLLOWERS = 25

[K=25] gamma_0 = [0.508, 0.8859, 0.5825, 0.9979, 0.9487, 
                  1.2054, 0.7978, 1.1213, 1.0609, 0.5898, 
                  0.5089, 0.8823, 1.397, 0.5289, 1.4615, 
                  1.2452, 1.2236, 0.6837, 1.0871, 1.2164, 
                  1.4091, 0.5412, 0.6019, 1.4698, 1.2961]

[K=25] gamma_1 = [-0.7729, -1.3156, -0.7763, -1.3603, -0.5086, 
                  -1.4511, -1.1425, -0.8588, -0.8788, -1.3293, 
                  -1.4006, -1.1964, -1.2798, -0.7629, -1.1591, 
                  -0.8165, -0.5269, -0.8079, -1.1463, -0.8059, 
                  -0.61, -1.0288, -0.9242, -1.2148, -0.8303]

[K=25] sigma   = [0.2312, 0.3776, 0.3288, 0.2208, 0.371, 
                  0.3137, 0.2826, 0.3637, 0.3031, 0.3498, 
                  0.2633, 0.2049, 0.2443, 0.335, 0.299, 
                  0.3376, 0.3179, 0.3348, 0.274, 0.2518, 
                  0.3362, 0.3297, 0.2025, 0.3192, 0.2576]
\end{verbatim}
\end{tcolorbox}
\caption{Experimental hyperparameter configuration, K=25.}
\label{app_fig:exp-25follow-conf}
\end{figure}
\begin{figure}[htbp]
\centering
\begin{tcolorbox}[colback=black!5!white, colframe=black!75!white,
  title=Experimental Hyperparameter Configuration 30 Followers,
  boxrule=0.5mm, width=\textwidth, arc=2mm, auto outer arc=true]
  \scriptsize
\begin{verbatim}
SEED = 31

MC_DISPLAY = 1000
MC_NPG = 1000

K_FOLLOWERS = 30

[K=30] gamma_0 = [0.508, 0.8859, 0.5825, 0.9979, 0.9487, 
                  1.2054, 0.7978, 1.1213, 1.0609, 0.5898, 
                  0.5089, 0.8823, 1.397, 0.5289, 1.4615, 
                  1.2452, 1.2236, 0.6837, 1.0871, 1.2164, 
                  1.4091, 0.5412, 0.6019, 1.4698, 1.2961, 
                  0.8589, 0.635, 1.1469, 1.4221, 0.7089]
                  
[K=30] gamma_1 = [-0.7729, -1.3156, -0.7763, -1.3603, -0.5086, 
                  -1.4511, -1.1425, -0.8588, -0.8788, -1.3293, 
                  -1.4006, -1.1964, -1.2798, -0.7629, -1.1591, 
                  -0.8165, -0.5269, -0.8079, -1.1463, -0.8059, 
                  -0.61, -1.0288, -0.9242, -1.2148, -0.8303, 
                  -1.295, -0.7739, -0.5535, -0.7648, -1.3359]
                  
[K=30] sigma   = [0.2312, 0.3776, 0.3288, 0.2208, 0.371, 
                  0.3137, 0.2826, 0.3637, 0.3031, 0.3498, 
                  0.2633, 0.2049, 0.2443, 0.335, 0.299, 
                  0.3376, 0.3179, 0.3348, 0.274, 0.2518, 
                  0.3362, 0.3297, 0.2025, 0.3192, 0.2576, 
                  0.3918, 0.2297, 0.3039, 0.2718, 0.3097]

\end{verbatim}
\end{tcolorbox}
\caption{Experimental hyperparameter configuration, K=30.}
\label{app_fig:exp-30follow-conf}
\end{figure}

\end{document}